\documentclass[USenglish]{article}
\usepackage{tikz}
\usepackage[utf8]{inputenc}%(only for the pdftex engine)
\usepackage[small]{dgruyter}
\usepackage{microtype}
\newcommand{\lrnb}{\overset{\leftrightarrow}{\nabla}}
\newcommand{\inn}{\mathrm{in}}
\newcommand{\out}{\mathrm{out}}
\newcommand{\KG}{\mathrm{KG}}

\newcommand\Int{\mathrm{Int}}

\newcommand\cl{\mathrm{cl}}
\newcommand\op{\mathrm{op}}
\renewcommand {\d}{\textup{d}}
\newcommand{\dd}{\textup{d}}
\newcommand{\Vol}{\textup{V}}
\newcommand{\ii}{\textup{i}}

\newcommand{\e}{\textup{e}}

\newcommand{\dS}{\textup{dS}}

\newcommand{\PJ}{\textup{PJ}}
\newcommand{\AdS}{\textup{AdS}}
\newcommand{\tAdS}{\widetilde{\textup{AdS}}}
\newcommand\supp{\mathrm{supp}}

\newcommand\F{\mathrm{F}}
\renewcommand\sc{\mathrm{sc}}
\newcommand\cW{\mathcal{W}}
\def\cZ{{\cal Z}}

\def\cV{{\cal V}}
\def\cJ{{\cal J}}
\def\cL{{\cal L}}

\def\cD{{\cal D}}

\def\cO{{\cal O}}

\def\cW{{\cal W}}

\def\bbbone{{\mathchoice {\rm 1\mskip-4mu l} {\rm 1\mskip-4mu l}
{\rm 1\mskip-4.5mu l} {\rm 1\mskip-5mu l}}}
\def\one{\bbbone}
\def\Texp{{\rm Texp}}
\def\T{\mathrm{ T}}
\newcommand{\beq}{\begin{equation}}
\newcommand{\eeq}{\end{equation}}

\def\theequation{\thesection.\arabic{equation}}
\def\init{\setcounter{equation}{0}}

\begin{document}

%  \articletype{a4paper}

  \author[1]{Jan Dereziński}
  \affil[1]{Department of Mathematical Methods in Physics, Faculty of Physics, \protect\\
University of Warsaw, Pasteura 5, 02-093 Warszawa, Poland,}
  \title{In-out approach to quantum fields.\\ Abstract formalism and applications to curved spacetimes}

\runningtitle{In-out approach to quantum fields}
  \abstract{
  We present a systematic account of the in-out approach to bosonic quantum fields, emphasizing the role of normalized transition amplitudes and time-ordered correlation functions between two, possibly distinct, quasifree vacua. We develop the formalism in an abstract setting and compare two approaches: canonical quantization, based on the Hamiltonian description of the dynamics, and the path-integral approach, based on the action functional. Under appropriate assumptions, both lead to the same formal perturbative expansion in terms of Feynman diagrams.
We then apply this framework to quantum field theory on curved spacetimes. Particular attention is paid to two complementary functional-analytic settings: the Krein space of solutions of the Klein–Gordon equation and the Hilbert space of square-integrable functions on spacetime. We discuss the construction of the in-out Feynman propagator and its relationship to the boundary value of the resolvent of a closed realization of the Klein–Gordon operator, distinguishing settings in which this relationship is established from those in which it remains conjectural.
The discussion illustrates how normalized in-out quantities can retain a mathematical meaning even when the corresponding Fock representations are not unitarily equivalent. Renormalization is beyond the scope of the present paper.
The paper is based in part on our joint work with Siemssen \cite{DS22} and
Ga\ss{} \cite{DGass}.
}
 % \classification[PACS]{...}

  \maketitle

\section{Introduction}

Suppose that we prepare a quantum state given by the vector
$A_\inn\Omega_\inn$, where $\Omega_\inn$ is the {\em in-vacuum} (e.g. the
ground state of the initial Hamiltonian), and $A_\inn$ is an operator
creating excitations on top of $\Omega_\inn$.  We want to measure an
observable $B$ after the evolution  described
by a unitary {\em scattering operator} $S$. 
According to the usual rules of
 Quantum Mechanics,  the {\em expectation value} of this measurement is
\beq (A_\inn\Omega_\inn| S^*BS A_\inn\Omega_\inn).\label{inin}\eeq
Computing \eqref{inin} is the goal of the {\em in-in approach}.

In many situations we prefer to compute a different
quantity. Suppose that at the end of the experiment we want to measure
$(A_\out\Omega_\out|\cdot A_\out\Omega_\out)$, where $\Omega_\out$ is the {\em out-vacuum}
(e.g. the ground state of the final Hamiltonian), and $A_\out$ creates
excitations on top of it.
The in- and out-vacuum can be distinct.
The main quantity of the {\em in-out
  approach} is the {\em normalized scattering amplitude}
\beq \frac{(A_\out\Omega_\out|SA_\inn\Omega_\inn)}{(\Omega_\out|S\Omega_\inn)}
\label{inout}\eeq

It is often much more convenient to compute in-out
quantities rather than in-in quantities,
especially in the context of Many Body Quantum Physics and
Quantum Field Theory.
 The formalism of Feynman
diagrams yields easily perturbative expansions for \eqref{inout}.

An annoying feature of the formula  \eqref{inout} is the division
by the  {\em overlap between the in- and out-vacuum} ${(\Omega_\out|S\Omega_\inn)}$. 
 If 
it is not
zero, then by multiplying \eqref{inout} by the overlap  we  obtain the
usual scattering amplitude. Thus in principle  from \eqref{inout} we
can compute
\eqref{inin} for all observables.

If the in- and
out-representations  are not unitarily equivalent,
then this overlap is zero, and the corresponding
 absolute scattering amplitudes 
are ill-defined. 
 However, normalized
scattering amplitudes tend to be well-defined even in this case, so that one can compute
their {\em branching ratios}.
 This
is clearly visible when the evolution is generated by a quadratic Hamiltonian, see Section \ref{In-in and in-out approach for linear dynamics}.

Instead of the normalized scattering operator, we may want to compute
 normalized
 {\em time-ordered expectations of fields} between the in- and out-vacuum.
As for the scattering operator, the normalization involves
dividing by the overlap of the in- and out-vacuum. Without this
normalization, correlation functions could easily be ill-defined.
%They are given by  a formal series  of {\em Feynman 
%diagrams}. In order to evaluate these diagrams, at each line one needs
%to insert the  {\em 
 % in-out Feynman propagator}. 
Normalized 
scattering
  amplitudes between the {\em in-} and {\em out representation}
can be computed from
correlation functions.

Our paper is devoted to   perturbative  in-out
approach to Quantum Field Theory.
First we describe its basics in an abstract setting,
which   can be used  in
various  contexts, including nonrelativistic Many Body Quantum Physics.
Then 
we apply it to Quantum Field Theory
on curved spacetimes. 

We restrict ourselves to  bosonic scalar fields. 
Dirac fermions and spin-1 bosons
 need  minor modifications.
We plan to discuss them in a separate paper.

We assume that the perturbation decays sufficiently fast in the past and in the future.
We do not discuss renormalization.

%time-dependent perturbation, we will need to  divide by the
%overlap to remove ``diagrams without external legs''. But even if we
%are interested in time-independent perturbations, their honest treatment
%involves ``switching on'' and ``switching off'' the perturbation, and
%then going to the so-called adiabatic limit. Thus the division by the
%overlap is still needed.
Let us describe the plan of the paper.

In Section \ref{In-in and in-out approach for linear dynamics}
we discuss briefly linear dynamics, which are generated by quadratic Hamiltonians.
They provide a good explicitly solvable illustration of both  in-in and in-out formalism.

In Section \ref{Gaussian/Fresnel integrals and Feynman diagrams}
 we say a few words about the method of Feynman diagrams, which are the main tool of our paper.

  In Section \ref{Abstract framework of perturbative Quantum Field 
    Theory} we discuss the in-out approach in an abstract setting.
%  ,  which applies to various problems in physics.
  %The presentation is somewhat formal, or
%``physicists style''. It can easily be made rigorous.
We consider a theory with sufficiently strong cutoffs,
so that there are no issues with renormalization or infinite degrees
of freedom. We expect that the approach which works with cutoffs
should  survive when the cutoffs are removed.
%---this is usually a good strategy in physics.

We discuss two basic formalisms for deriving  perturbation expansions:
\begin{enumerate}
\item the {\em on-shell} or the {\em canonical quantization} formalism;
\item the {\em off-shell} or the {\em path-integral} formalism.
    \end{enumerate}
    The former uses a time evolution of  operators on a Hilbert space.
    %The spacetime needs to
%be represented as the Cartesian product of time and a
%Cauchy surface.
    The free dynamics generated by a quadratic Hamiltonian
is perturbed by an interaction term, a polynomial in fields multiplied
by a {\em coupling constant} $\lambda$. We always assume that the
interaction  decays fast in the future and the past. When evaluating various terms
in the perturbation expansion
we
commute creation  operators to the left and annihilation operators  to
the right, picking up commutators which yield the Feynman propagator
between the (free) in- and out vacuum. The resulting expressions   can
be labelled by Feynman diagrams. This procedure is the essence of the
so-called {\em Wick Theorem} \cite{Wick}.

The off-shell formalism represents the generating function as the integral of a
certain formal expression over trajectories. Its integrand has the
form $\e^{\ii S}$, where
$S$ is the action, which can be split
into  a ``free'' (quadratic) part  $S_0$ and an ``interaction''
$\lambda S_1$. Using the
standard rules of computing perturbed  Fresnel
integrals, we can represent this integral as a sum over Feynman diagrams.
%On a curved spacetime, in principle, the path integral is
%coordinate free--we do not have to repesent the spacetime as the
%product of time and a Cauchy surface.
We do not need to use the operator
language--the
information about operators is encoded in correlation functions.

The two  formalisms are essentially equivalent to one another, at
least for asymptotically stationary stable systems.
Superficially, they  look
  quite different and involve different mathematical
  objects.

In  Section \ref{Propagators on curved spacetimes} a mathematical theory of propagators
on curved spacetimes is sketched. This section is mostly a resum\'e{} of our paper
with C. Ga\ss{} \cite{DGass}. It
can be read independently of Sect.  \ref{Abstract framework of perturbative Quantum Field 
    Theory}. The reader does not have to
know anything about quantization---however he/she should be
comfortable with elementary operator theory.
More precisely,  we consider a manifold $M$ equipped with a
Lorentzian globally hyperbolic 
metric.
The differential operator  whose symbol is given by the
metric  is
called the   {\em d'Alembertian}, and denoted $\Box$. 
The  {\em Klein-Gordon operator} is the d'Alembertian
perturbed by 
a real {\em scalar potential} $Y(x)$
\beq K:=-\Box+Y(x).\eeq

The off-shell and on-shell approaches 
 suggest  different functional-analytic settings for studying the 
  Klein-Gordon equation on curved spacetimes. The off-shell approach is naturally formulated in terms of the Hilbert space $L^2(M)$. 
 The  on-shell approach involves the Krein space $\cW_\KG$ of solutions to 
    the Klein-Gordon equation.

    Following \cite{DS18,DS19,DS22,DGass}, we colloquially use the term  {\em propagator}
for various  distinguished Green functions and bisolutions 
motivated by   Quantum Field Theory.
By a {\em Green function} of the Klein-Gordon equation we mean a
distribution % $G^\bullet$
on  $M\times M$ which is the integral kernel of a formal
inverse of the Klein-Gordon operator.
A {\em bisolution} of the Klein-Gordon equation  is a distribution 
on $M\times M$ annihilated by the Klein-Gordon operator in both
arguments.
%satisfying\begin{align}
%  (-\square_{x}+Y(x)) G^\bullet(x,y)
%&  = \delta(x,y)= (-\square_{y}+Y(y)) G^\bullet(x,y),\\
 % (-\square_{x}+Y(x)) G^\bullet(x,y)
  %&= 0= (-\square_{y}+Y(y)) G^\bullet(x,y).
%\end{align}
 Let us list the most important propagators:
\begin{enumerate}\item the {\em retarded/advanced propagator} $G^\vee/G^\wedge$;
\item the {\em Pauli-Jordan propagator}, also called the {\em
    commutator function}, $G^\PJ:=G^\vee-G^\wedge$;\item {\em
    Feynman/anti-Feynman propagators} $G_{\alpha,\beta}^\F/G_{\alpha,\beta}^{\bar\F}$;
\item 
{\em  Wightman/anti-Wightman
  two-point functions}, also called
{\em positive/negative frequency bisolutions}, $G_{\alpha,\beta}^{(+)}/G_{\alpha,\beta}^{(-)}$.
  \end{enumerate}

There are many kinds of globally hyperbolic spacetimes on which one
can analyze the above propagators. We briefly discuss a few of them, following
mostly \cite{DGass}:
          {\em         \begin{enumerate}
                     \item Stationary stable spacetimes.
                       \item Asymptotically stationary stable
                         spacetimes.
                         \item Friedman-Lemaître-Robertson-Walker
                           spacetimes.
                         \item Global patch of de Sitter space.
                                                    \item Poincar\'e{} patch of de Sitter space.
                         \item Anti-de Sitter space.
                         \end{enumerate}
 }

The subscripts $\alpha$ and $\beta$
at Feynman/anti-Feynman and
  Wightman/anti-Wightman functions are the labels of  the vacuum on
  the left, resp. on the right of the expectation value. In most of
  the literature one considers single-vacuum  propagators, that is  with $\alpha=\beta$. In fact every
  Wightman function $G_{\alpha,\alpha}^{(+)}$  
 determines a Fock state of the quantized theory. Hence it is often called
 a {\em state}. Two-vacuum
  Wightman functions or Feynman propagators, with possibly
  $\alpha\neq\beta$ are typical for the in-out approach.

  In applications  $\beta$ usually corresponds to the
  in-state and $\alpha$ to the out-state. For asymptotically stationary
  and stable Klein-Gordon equations we have a natural choice of in- and
  out-states. One of the most striking
  features of the theory of propagators is the identity between the corresponding
 {\em in-out Feynman propagator} and the {\em operator-theoretic Feynman
 propagator}, defined as the boundary value from above at zero of the
 resolvent of the Klein-Gordon operator. This identity presupposes
 that the Klein-Gordon operator can be naturally defined  as a
 self-adjoint operator in the sense of $L^2(M)$, which is a nontrivial
 question, positively answered under some assumptions in the  mathematical
 literature \cite{NT23,NT23_2,V20}.

In Section \ref{Perturbative Quantum Field Theory on curved
  spacetimes}
we put together the two previous sections and we discuss the in-out
approach to QFT on curved spacetimes. The starting point is
%well-known
%and decribed in numerous sources:
the construction of a net of
algebras of free fields. Its main ingredient  is the Pauli-Jordan
propagator, which through the so-called Peierls bracket defines
canonical commutation relations of the fields.
Then we can add interaction (a local polynomial in the fields, possibly of
degree more than two) to define the normalized generating function,
and then the normalized scattering operator.

In the path integral
formalism one starts from the free Lagrangian with the density
\beq \cL_0(x)=-\frac12
g^{\mu\nu}(x)\partial_{\mu}\phi(x)\partial_\nu\phi(x)-\frac12Y(x)\phi(x)^2.\eeq Then
one adds the interaction term, a local polynomial in $\phi$. We  evaluate the resulting path integral as a
formal power series labelled by Feynman diagrams. At each line, the
 operator-theoretic Feynman propagator needs to be inserted. The
formalism is in principle coordinate-free.

In the canonical quantization approach we first represent the
spacetime as $\mathbb{R}\times\Sigma$, the product of time and a Cauchy surface. We pass to the Hamiltonian formalism. The
free Hamiltonian yields a linear dynamics of the field, which is used
in the so-called interaction picture. We seem to have more freedom in
choosing the in- and out-states than in the path-integral
approach. Anyway, for asymptotically stationary and stable spacetimes,
with the natural choice of in- and out-states, the  perturbation
expansions in the canonical approach 
and in the
path-integral approach are the same.

Let us list how various
   propagators  can be expressed in terms of quantum fields:
                                      \begin{align}
                                        [\hat\phi(x),\hat\phi(y)]&=-\ii G^\PJ(x,y)\one;\\
                                        \big(\Omega_\alpha|\hat\phi(x)\hat\phi(y)\Omega_\alpha\big)&= G_{\alpha}^{(+)}(x,y) ; \label{2point2}
\\
                                        \ii\big(\Omega_\alpha|\T\big(\hat\phi(x)\hat\phi(y)\big)\Omega_\alpha\big)&=
                                                                                                                 G_{\alpha}^\F(x,y)
                                                                                                                 ;\label{2feyn}
                                        \\
\frac{\big(\Omega_\alpha|\hat\phi(x)\hat\phi(y)\Omega_\beta\big)}{(\Omega_\alpha|\Omega_\beta)}&= G_{\alpha,\beta}^{(+)}(x,y) ; \label{2state1}
\\
                                        \ii\frac{\big(\Omega_\alpha|\T\big(\hat\phi(x)\hat\phi(y)\big)\Omega_\beta\big)}{(\Omega_\alpha|\Omega_\beta)}&=
                                                                                                                                                     G_{\alpha,\beta}^\F(x,y) .                                                                                                                     \label{2state2}
\end{align}
The formulas for {\em two-vacuum 2-point functions}
\eqref{2state1} and for {\em two-vacuum Feynman propagators}
\eqref{2state2} involve division by the overlap
$(\Omega_\alpha|\Omega_\beta)$. Therefore, they are well defined only
for equivalent representations of CCR, when this overlap is non-zero.
 However, these
two-vacuum functions are well defined from the operator theory of
Sect.
\ref{Propagators on curved spacetimes}, also
for non-equivalent representations!

If the free in- and out-vacuum are the same, which is true if the free
Hamiltonian is stationary, then one uses a one-vacuum Feynman
propagator, as in \eqref{2feyn}.
However, even in this case, if the perturbation is time-dependent, the
interacting in- and out-vacua are usually different. 

If the free in- and out-vacua are different, which typically arises
when the free Hamiltonian is time-dependent, then we have to use a 
two-vacuum Feynman propagator, as in \eqref{2state2}.

%As we have already mentioned, in the in-out formalism one often  divides various objects by the
%overlap. In \eqref{2state1} and in \eqref{2state2},
% we divide by the overlap of the free in- and out-vacua.
%In the definition of the normalized scattering operator we divide by
%the overlap of the interacting vacua.
%If this overlap is nonzero, then  the normalized scattering operator is
%proportional to a (formal) unitary operator, so in principle we could retrieve
%the usual (unnormalized)  scattering operator. It is however striking that the in-out
%formalism works even if this overlap is zero, and we cannot define the
%usual scattering operator. Normalized scattering ampolitudes
%are  often well defined (as a formal power series) even when  usual
%scattering amplitudes are not.

 In  QFT on curved spacetimes
Feynman diagrams with loops
are often
ill-defined. They
need to be renormalized. This will not be discussed
in  this paper.  In the literature it has been proven
that similar expansions obtained within the in-in approach on curved spacetimes can
be renormalized  using the Epstein-Glaser method \cite{brunetti-fredenhagen,hollands-wald1,hollands-wald2,hollands-wald3}.  We expect that
expansions from  the in-out approach can also be
renormalized, e.g. by adapting the Pauli-Villars or BPHZ
method. Both approaches should be equivalent. Actually, I expect that properly formulated renormalization in the in-out approach is significantly simpler than  the Epstein-Glaser approach.

The  in-out approach uses the usual formalism of  Feynman diagrams. 
In the in-in approach  one typically applies the
{\em Schwinger-Keldysh formalism} \cite{Schw,Kel} see
\cite{StvL,St,BrPe,Kam,CSHY} for a modern exposition. Schwinger-Keldysh
diagrams have lines that go forward in
time, then they go back.  They need several kinds of
propagators. Altogether the 
formalism of Schwinger-Keldysh diagrams is usually much more complicated than
the in-out formalism using Feynman diagrams.

 The formalism of Feynman diagrams goes back to  Feynman \cite{Feyn1,Feyn3,Feyn4}, was formalized by Dyson \cite{Dyson,Dyson2} and is used in most
standard textbooks on Quantum Field 
Theory on the Minkowski space  
\cite{bogoliubov,bjorken,IZ,JR,Sch}. In these textbooks both the free theory and the perturbation are stationary. Therefore, the in- and out-vacua are the same.
In particular, we do not see two-vacuum Feynman 
propagators.
It may seem  that there is no
distinction between the in-out and in-in approach in this
case. However 
if one tries to give a more satisfactory justification of the formalism, one is essentially forced 
to  {\em switch on} and {\em switch off} the perturbation. The
 stationary system is retrieved at the end in the
so-called {\em adiabatic limit} \cite{Duch}. Thus the in-vacuum and out-vacuum become transiently different and
 we need to use the in-out
approach for a justification of our theory. In the literature this
justification is often skipped and one takes it for granted that the
approach through Feynman diagrams, Dyson equations, etc.  works.

It seems that the need to "switch on" and "switch off" the interaction was
 first realized by Gell-Mann and Low \cite{GMLow}. In particular, in \cite{GMLow} one can see the division by the overlap, a typical sign of the in-out formalism. 
 Thus the in-out formalism often appears in the literature as a technical step that leads to the Feynman formalism for stationary systems. 
For instance, the 
work on the Bose gas by Beliaev
\cite{B_58_1,B_58}
was also devoted to  stationary (nonrelativistic) quantum systems. However in formula (2.4) of his first paper
 one can see a division by the
overlap---so there is a hint of the in-out approach, even though the reader has to figure out the unexplained elements of the justification.

The formalism of path integrals for unitary evolution and scattering operator was first developed by Feynman
\cite{Feyn2,FeynHibbs}.
A particularly clear comparison of the canonical quantization and path integral approaches can be found in \cite{Schwartz}.

Many sources on QFT on curved spaces, especially the older ones, use 
path integrals and the  in-out formalism, along the lines of this paper
 \cite{DeW1,DeW2,Parker,CaRa,BePa,BirrellDavies,PT}. In
particular, for generic spacetimes one has to use  in-out
correlation functions, and the in-out two-vacuum Feynman propagator.
See for instance the formula (9.13) of
\cite{BirrellDavies}, which contains explicitly a division by the
overlap of the in- and out-vacuum.

One can develop QFT  using the
Epstein-Glaser method \cite{EG0,EG,Scharf,Duetsch} instead of Feynman diagrams. This method
involves constructing recursively formal perturbation expansion for the in-in scattering
operator  in the position representation. It generalizes quite
easily to curved space-times, and this is why in recent years it
has been popular in the mathematical literature on QFT on curved spacetimes \cite{hollands-wald2,BF,Rejzner}. It is very
different from both the Feynman and Schwinger-Keldysh method. In
particular, to our understanding, its combinatorics is much more
complicated than in diagrammatic approaches. It is
rarely used by physicists for actual computations.

The basic algebraic framework for QFT on curved spacetimes is
inspired by the Haag-Kastler  and Wightman
axioms for QFT on Minkowski space. It can be found e.g. in \cite{Wald, hollands-wald2,BF,Rejzner}.
After introducing abstract local algebras, most of these works stay in a single representation--they use a
version of the in-in approach. In particular, the two-state Feynman
propagator is rarely mentioned.

%Let us stress that the relevance of this  formalism goes far beyond
%the setting of curved spacetimes and is actually much more natural than
%the in-in formalism. Whenever we deal with time-dependent
%Hamiltonians, the simplest formulas are usually obtained by applying
%the in-out formalism of Feynman diagrams.
%Actually, when our system is stationary, and one could think that 

There exists a large literature on mathematical theory of 
the Klein-Gordon equation. Here are
a few monographs on this subject:
\cite{BF,bar,BirrellDavies,PT,Gerard,Rejzner}. Nevertheless, the point
of view presented in Section
\ref{Propagators on curved spacetimes}: deriving propagators as integral kernels of
certain operators in an appropriate functional-analytic setting is
usually hidden in these references. This point of view was stressed in
our
papers:  in collaboration with Siemssen 
\cite{DS18,DS19,DS22} and  with Ga\ss{} \cite{DGass}. 

Quantum field theory on curved spacetimes inspired a number of
mathematical  works
using advanced tools of {\em microlocal analysis}. A lot of work was
devoted to finding states (Wightman 2-point functions) that satisfy
the {\em Hadamard condition} \cite{Gerard,GW17,GW19}. 
 \cite{DuHor} described four parametrices (inverses modulo smoothing operators) to the d'Alembertian: retarded, advanced, Feynman and anti-Feynman.
There are also works
devoted to the in-out Feynman propagator \cite{GW19,GW20,G-RHVa,BaDG-R,VaWr} and the
self-adjointness of the d'Alembertian
\cite{NT23,NT23_2,V20} and the equality of the operator-theoretic and in-out Feynman propagator \cite{Ta}. A recent paper \cite{MoVa} discusses in
detail quantum fields on
asymptotically Minkowskian spacetimes and the corresponding in-out
Feynman propagator from the point of view of microlocal analysis.

%It is impossible to give a full bibliography to such a vast
%subject. Selected references will be mentioned when I discuss various
%specific topics.

The in-out formalism  is  used  in the literature since the early days of QFT.
The vacuum persistence amplitude $(\Omega_\out |\Omega_\inn)$ was discussed already by Schwinger in \cite{Schwinger}.
 A discussion of normalized in-out amplitudes, two-vacuum propagators and Feynman rules in pair-creating backgrounds can be found in the monograph \cite{FGSh}, see also \cite{rumpf1,DoPa}. Nevertheless, it is difficult to find a systematic exposition  of the in-out formalism similar to ours.
In our paper we present both this formalism in its abstract form, and 
 its   applications to curved spacetimes.
At some points we prefer to use nonrigorous "physicist's style". With little effort our text can be made  rigorous.

%Many authors stress that  the formalism of local algebras described above allows us to work locally, on a
%small globally hyperbolic
%patch of the spacetime. This is often viewed as an important  advantage of this
%approach.                                   

As a final part of the introduction, let us mention some weak points of the in-out approach, which partly explain its limited popularity in the recent mathematical literature.

The in-out approach does not seem to be
well-adapted to the {\em de Sitter space} \cite{DoPa,HMM11}. On this space there are natural
candidates for in- and out-states, however they are non-Hadamard, and
hence they are usually considered not to be  physical. Besides,  our
universe is usually described not by the global patch of de Sitter space,
but only by its {\em Poincar\'e{} patch} \cite{MP1,MP2}. The  ``Big Bang'' corresponds to the 
``past end'' of the Poincar\'e{} patch, and the natural initial state,
obtained by the usual positive/negative frequency splitting is
the so-called {\em Bunch-Davies} (or {\em Euclidean}) state, which is Hadamard. So, it seems
that 
 the in-in approach involving the Euclidean
state is here physically preferred. Note, however, that \cite{Pol,KroPol,Akh} argue in favor of the in-out approach for de Sitter space.

In  non-equilibrium statistical physics, when describing decay and
irreversibility, we often prefer the evolution of
observables in the in-in approach, rather than scattering
amplitudes between two representations \cite{BrPe,Kam,GlaPro}.

Finally, the in-in approach is well aligned with 
operator-algebraic methods: it involves positive states
rather than strange functionals of the form $(\Omega_\out|\cdot \Omega_\inn)$
typical for
 the in-out approach \cite{Wald}.

\section{In-in and in-out approach for linear dynamics}
\label{In-in and in-out approach for linear dynamics}
\init

It is instructive to start our analysis with the simple case of a dynamics  generated by a quadratic (possibly, time-dependent) 
bosonic Hamiltonian. The evolution is then linear
in fields and can be 
analyzed rather completely, see e.g. \cite{DeGe}.

Suppose that a quantum system is described by bosonic fields satisfying canonical commutation relations. Let
$\Omega_\inn$ and $\Omega_\out $ be the  in- and out-Fock
vacua. The fields can be decomposed into  creation/annihilation operators $\hat a_\inn(z)^*/\hat a_\inn(z)$ in the
in-representation and
the creation/annihilation operators $\hat a_\out(z)^*/\hat a_\out(z)$
in the out-representation, so that
\beq \hat a_\inn(z)\Omega_\inn=0,\quad \hat a_\out(z)\Omega_\out=0.\eeq

Suppose $S$ is the scattering operator obtained from the evolution generated by a
quadratic Hamiltonian.
It implements a Bogoliubov transformation
\begin{align}
  S \hat a_\inn(z)S^*= \hat a_\out(p z)+ \hat a_\out^*(q\bar z),\\
  S \hat a_\inn^*(z)S^*= \hat a_\out^*(p z)+\hat  a_\out(q\bar z).\end{align}
The canonical commutation relations are preserved by a Bogoliubov transformation, hence the operators $p, q$
% on the one-paricle space
satisfy
\[
p^*p-q^\T \bar q=\one,\ \ p^*q-q^\T \bar p=0,
\]
\[
pp^*-qq^*=\one,\ \ pq^\T -qp^\T =0.
\]

 With $d:=q\bar p^{-1}$ and $c=p^{-1}q$, one has the factorization:
  \begin{equation}\label{eq:R-factorization-real}
    \begin{bmatrix}
    p&q\\\bar q&\bar p\end{bmatrix}=
    \begin{bmatrix}
      \one & d \\
      0    & \one
    \end{bmatrix}
    \begin{bmatrix}
      p^{*-1} & 0      \\
      0       & \bar p
    \end{bmatrix}
    \begin{bmatrix}
      \one   & 0    \\
      c^* & \one
    \end{bmatrix}
    ,
  \end{equation}
which can be used to compute the scattering operator:
\begin{align}
S= \alpha (\det
pp^*)^{-\frac{1}{4}}\e^{-\frac12\hat
  a_\out^*(d)}\Gamma\bigl((p^*)^{-1}\bigr)\e^{\frac12\hat a_\inn( c)},
\label{metap2}
\end{align}
where $\hat a(c)$ is the 2-state annihilation operator given by $c$,
$\hat a^*(d)$ is the 2-state creation operator given by $d$, 
$\Gamma(p)$ is the 2nd quantization of the operator $p$, $\alpha\in\mathbb{C}$, $|\alpha|=1$, see e.g. \cite{DeGe}.
Note that $\det
pp^*<\infty$, so that $(\Omega_\out|S\Omega_\inn)\neq0$, iff the Shale condition \cite{Shale,Wald2} is satisfied, and then
$\Omega_\inn$ and $\Omega_\out$ generate equivalent representations of
the CCR. Only in this case $S$ is well-defined. However,  if 
 $\det
pp^*=\infty$, then
\begin{align}
\tilde  S=\frac{S}{(\Omega_\out |S\Omega_\inn)}=\e^{-\frac12\hat
  a_\out^*(d)}\Gamma\bigl((p^*)^{-1}\bigr)\e^{\frac12\hat a_\inn( c)},
\label{metap2.}
\end{align}
is also well-defined (however, only as an unbounded quadratic form).

A similar story is valid for fermionic quadratic Hamiltonians \cite{DeGe}, except 
that there are exceptional cases when  the in-representation is 
equivalent to the 
out-representation, and
the overlap is zero. When this happens, the normalized scattering
operator $\tilde S$ is ill-defined.

\section{The method of Feynman diagrams}
\label{Gaussian/Fresnel integrals and Feynman diagrams}
\init

In this section we briefly discuss
the method of Feynman diagrams, one of the
most successful techniques in physics. It is the main tool of
organizing perturbation expansions of the in-out approach.

Feynman diagrams can be used to compute formal perturbation expansions
of several kinds of expressions:
\begin{enumerate}
\item   perturbed  Gaussian integrals;
\item perturbed Fresnel integrals;
  \item evolutions or  scattering operators  on Fock spaces.
  \end{enumerate}

In our paper we will  not use Gaussian
 integrals (except for a brief mention about the Euclidean approach).
 Nevertheless, it is instructive to start with a brief description of Feynman diagrams as a tool to compute
 perturbed Gaussian integrals. We do this
 in 
 Subsect. \ref{Gaussian integrals and Feynman diagrams}, (see also \cite{DeGe}). This is the simplest setting where Feynman diagrams appear. 
  
Perturbed Fresnel integrals algebraically look almost the same as
   Gaussian integrals. Their special feature is the famous $\ii 0$ (or $\ii\epsilon$)
  in the denominator of the Feynman propagator.
 They will be described in an abstract setting in Subsect. \ref{Fresnel
   integrals and Feynman diagrams}, and then applied in the
 path-integral approach, see
Subsect. \ref{Full dynamics as a path integral}.

 Feynman diagrams used to evaluate an evolution on
Fock spaces are explained 
in
 Subsect. \ref{Feynman diagrams from canonical quantization}, where they are used 
 in the context of canonical quantization.
This is the original application of Feynman diagrams, which appears
in all textbooks on QFT and in \cite{DeGe}.

Note that we will use very few
pictures. We assume that the reader is familiar with
the basic idea of Feynman diagrams and he/she will easily  guess the
graphical form of these diagrams from  algebraic formulas.

\subsection{Gaussian integrals and Feynman diagrams}
\label{Gaussian integrals and Feynman diagrams}

Let us start with integrals wrt a
Gaussian measure, which mathematically is the cleanest setting for
 the method of Feynman diagrams. It is also the main tool in Euclidean Quantum Field Theory \cite{GJ}.
 
 Let us  fix a positive operator $A^{-1}$ on a certain real
 Hilbert space. It will be convenient to
assume that it has the integral kernel $A^{-1}(\xi,\eta)$.
If the
dimension of the space is finite and equal $d$, then we have the
formula
\begin{align}\label{gauss1}
&\int\exp\Big(-\frac12\int\int A^{-1}(\xi,\eta)\phi(\xi)\phi(\eta)\dd
  \xi\dd \eta-\int J(\xi)\phi(\xi)\dd \xi\Big)\dd\phi\\
  =&(2\pi)^{\frac{d}{2}}(\det A)^{\frac12}\exp\Big(\frac12\int\int A(\xi,\eta)J(\xi)J(\eta)\dd 
            \xi\dd \eta\Big).\notag
\end{align}
Here is a useful slight generalization of \eqref{gauss1}: Let
$S(\phi)$  be a second degree complex polynomial in $\phi$  with $\mathrm{Re}\partial_\phi^2S$ strictly positive definite. Then
\beq\int \e^{-S(\phi)}\d \phi=(2\pi)^{\frac{d}{2}}(\det\partial_\phi^2 S)^{-\frac12}\e^{-S(\phi_\cl)}
,\label{saddle}\eeq
where $\phi_\cl$  solves $\partial_\phi S(\phi_\cl)=0$.

If $d=\infty$, then  \eqref{gauss1} no longer makes sense. However,
one can define
the Gaussian measure with
covariance $A$ given by the formal expression
\beq
\exp\Big(-\frac12\int\int A^{-1}(\xi,\eta)\phi(\xi)\phi(\eta)\dd 
\xi\dd \eta\Big)\cD\phi,\label{gauss}\eeq
where $\cD\phi$ is the ``Lebesgue measure'' in
infinite dimension  properly normalized so that \eqref{gauss} is
probabilistic.
Note that there exists a rigorous formalism which allows us to
interpret \eqref{gauss} as a measure on an infinite dimensional
space, see e.g. \cite{DeGe}. In particular, we have the identity
\begin{align} & \frac{\int \exp\Big(-\frac12\int\int A^{-1}(\xi,\eta)\phi(\xi)\phi(\eta)\dd 
  \xi\dd \eta-\int J(\xi)\phi(\xi)\dd \xi\Big)\cD\phi}
  {\int \exp\Big(-\frac12\int\int A^{-1}(\xi,\eta)\phi(\xi)\phi(\eta)\dd 
             \xi\dd \eta\Big)\cD\phi}
  \\[2ex]=&
 \exp\Big(\frac12\int\int A(\xi,\eta)J(\xi)J(\eta)\dd 
            \xi\dd \eta\Big).\label{feyn3}\end{align}

          Consider a function  $P(\phi)$, typically a polynomial or an
          analytic function. We would like to integrate it  with respect to a Gaussian measure.
The integration can be converted into  differentiation with the help
of the following two equivalent identities:
\begin{align}\label{feyn0}
  &\frac{\int P(\phi)\exp\Big(-\frac12\int\int A^{-1}(\xi,\eta)\phi(\xi)\phi(\eta)\dd 
  \xi\dd \eta\Big)\cD\phi}
  {\int \exp\Big(-\frac12\int\int A^{-1}(\xi,\eta)\phi(\xi)\phi(\eta)\dd 
             \xi\dd \eta\Big)\cD\phi}
  \\[2ex]=&
       \exp\Big(\frac12\int\partial_{\phi(\xi)}A(\xi,\eta)\partial_{\phi(\eta)}\dd
       \xi\dd \eta\Big)
       P(\phi)\Big|_{\phi=0}\label{feyn1.}\\[2ex]
  =&P(\partial_q)
 \exp\Big(\frac12\int\int q(\xi) A(\xi,\eta) q(\eta)\dd \xi\dd \eta\Big)
     \Big|_{q=0}.\label{feyn2.}
  \end{align}
Let us write
$P$ as the sum of monomials:
\beq
P(\phi)=\sum_{n=0}^\infty \int\dots\int P_n(\xi_1,\dots,\xi_n)\phi(\xi_1)\cdots\phi(\xi_n)\dd
\xi_1\cdots\dd \xi_n.\eeq
Then
both \eqref{feyn1.} and \eqref{feyn2.} can be interpreted as a sum of 
terms labelled  by {\em Feynman diagrams}. 
Each  line in a Feynman diagram corresponds to  $A(\xi_1,\xi_2)$,
and each vertex to one of the monomials.

Note that \eqref{feyn1.} and \eqref{feyn2.} 
 suggest two slightly different
presentations of {\em Feynman rules} for drawing these
diagrams. According to \eqref{feyn1.} we first draw the vertices, and
then connect some of them with lines; according to \eqref{feyn2.} we
first draw a few lines, and then connect some of them with vertices.

\subsection{Fresnel integrals and Feynman diagrams}
\label{Fresnel integrals and Feynman diagrams}

Let now $C$ be a self-adjoint operator on a real Hilbert space. $C$
does not have to be positive
definite, but should have a zero nullspace.  Replace $A^{-1}$ with $\pm\ii C$
in the Gaussian measure.  Thus instead of Gaussian integrals we consider
{\em Fresnel integrals}, which are useful when we consider path integrals  for a quantum evolution  \cite{AH-KM}

Let us again start from finite dimension $d$.
Then we have the
formula
\begin{align}
&\int\exp\Big(\pm\frac\ii2\int\int C(\xi,\eta)\phi(\xi)\phi(\eta)\dd
  \xi\dd \eta\pm\ii\int J(\xi)\phi(\xi)\dd \xi\Big)\dd\phi\label{gauss2a}\\
  =&(\pm2\ii\pi)^{\frac{d}{2}}(\det(C\pm\ii0))^{-\frac12}\exp\Big(\mp\frac\ii2\int\int (C\pm\ii0)^{-1}(\xi,\eta)J(\xi)J(\eta)\dd 
            \xi\dd \eta\Big), \notag
\end{align}
where \eqref{gauss2a} is interpreted as
an oscillatory integral \cite{Hormander1}.

For further reference, we can reformulate this as follows: If
$S(\phi)$  is a second degree real polynomial in $\phi$, where
$\partial_\phi^2S$ is nondegenerate, then 
\beq\int \e^{\ii S(\phi)}\d
\phi=(2\ii\pi)^{\frac{d}{2}}\big(\det(\partial_\phi^2 S +\ii0)\big)^{-\frac12}\e^{\ii S(\phi_\cl)}
,\label{saddle2}\eeq
where $\partial_\phi S(\phi_\cl)=0$.

Note the following analogue of \eqref{feyn3}:
\begin{align} \label{feyn3a}
  & \frac{\int \exp\Big(\pm\frac\ii2\int\int C(\xi,\eta)\phi(\xi)\phi(\eta)\dd 
  \xi\dd \eta\pm\ii\int J(\xi)\phi(\xi)\dd \xi\Big)\cD\phi}
  {\int \exp\Big(\pm\frac\ii2\int\int C(\xi,\eta)\phi(\xi)\phi(\eta)\dd 
             \xi\dd \eta\Big)\cD\phi}
  \\[2ex]=&
 \exp\Big(\mp\frac\ii2\int\int (C\pm\ii0)^{-1}(\xi,\eta)J(\xi)J(\eta)\dd 
            \xi\dd \eta\Big).\label{feyn3b}
\end{align}

\eqref{feyn1.} and \eqref{feyn2.} have
 the obvious ``Fresnel analogues", which also lead to Feynman diagrams:
\begin{align}
  &\frac{\int P(\phi)\exp\Big(\pm\frac\ii2\int\int C(\xi,\eta)\phi(\xi)\phi(\eta)\dd 
  \xi\dd \eta\Big)\cD\phi}
  {\int \exp\Big(\pm\frac\ii2\int\int C(\xi,\eta)\phi(\xi)\phi(\eta)\dd 
             \xi\dd \eta\Big)\cD\phi}
  \\[2ex]=&
       \exp\Big(\pm\frac\ii2\int\partial_{\phi(\xi)}(C\pm\ii0)^{-1}(\xi,\eta)\partial_{\phi(\eta)}\dd
       \xi\dd \eta\Big)
       P(\phi)\Big|_{\phi=0}\label{feyn1}\\[2ex]
  =&P(\partial_q)
     \exp\Big(\pm\frac\ii
     2\int\int q(\xi) (C\pm\ii0)^{-1}(\xi,\eta) q(\eta)\dd \xi\dd \eta\Big)
     \Big|_{q=0}.\label{feyn2}
  \end{align}
Now the lines of Feynman diagrams correspond to
$\pm\ii(C\pm\ii0)^{-1}$, which is an abstract version of the Feynman propagator.

\section{In-out approach to quantum fields}
\label{Abstract framework of perturbative Quantum Field Theory}
\init

In this section we present the in-out approach in an abstract
setting. The fields will be labelled by a set $\Sigma$, which can mean
e.g. various modes, or points in a Cauchy surface. At some places we
will  not be fully rigorous, ``physicist's style''. We will describe an
algorithm to derive  formal perturbation expansions labelled by
Feynman diagrams. The terms in this expansion are integrals
involving  the in-out Feynman propagator. In practice,
e.g. in  interacting theories on curved spacetimes, these
expressions may be ill-defined, and will require renormalization. As
we mentioned in the introduction, we
will not discuss renormalization in this paper.

We present two formalisms:
\begin{enumerate}
\item the canonical quantization approach in Subsections \ref{Classical
    fields in Hamitonian formalism}---Subsections \ref{Scattering operator in canonical formalism};
\item the path integral formalism
  in Subsections
  \ref{Action integral}---\ref{Full dynamics as a path integral}.
\end{enumerate}
Properly interpreted, they produce the same perturbation expansion
for the generating function.

\subsection{Classical fields in Hamiltonian formalism}
\label{Classical fields in Hamitonian formalism}

Consider {\em time zero classical fields} $\phi(\xi)$, $\pi(\eta)$, $\xi,\eta\in\Sigma$.
We will usually (especially 
after quantization)  ``smear" them
\beq\phi[f]=\int f(\xi)\phi(\xi)\d\xi,\eeq
where $\d\xi$ is an appropriate measure on $\Sigma$ and $f$ is a ``test function''.

Their Poisson bracket is defined by 
\begin{align}
  \{\phi(\xi),\phi(\eta)\}=\{\pi(\xi),\pi(\eta)\}&=0,\\
  \{\phi(\xi),\pi(\eta)\}&=\delta(\xi,\eta).
  \end{align}
 The last  identity should be interpreted in terms of {\em smeared fields} as
\beq
\{\phi[f],\pi[g]\}=\int f(\xi)g(\xi)\d\xi.\eeq

\subsection{Free evolution}

  We consider a time-dependent classical Hamiltonian
 $\mathbb{R}\ni t\mapsto H_0(t)$ given by a quadratic expression in
 $\phi,\pi$
 \begin{align}\label{quad1}
 &H_0(t)\\
 =&\frac12\int\int k(\xi,\eta)\phi(\xi)\phi(\eta)\dd\xi\dd\eta\\\notag
 +\frac12&\int\int g^{-1}(\xi,\eta)\Big(\pi(\xi)-\int b(\xi,\xi')\phi(\xi')\dd\xi'\Big)\Big(\pi(\eta)-\int b(\eta,\eta')\phi(\eta')\dd\eta'\Big)\dd\xi\dd\eta
%& H_0(t)=\int\Big(\frac12 H_{0,\phi\phi}(t,\xi,\eta)\phi(\xi)\phi(\eta)\\
%&+H_{0,\phi\pi}(t,\xi,\eta)\phi(\xi)\pi(\eta)+\frac12H_{0,\pi\pi}(t,\xi,\eta)\pi(\xi)\pi(\eta)\Big)\d\xi\d\eta
,\end{align}
where we  suppress the time $t$ in the notation, and assume that $k$, $g$ are symmetric and  $b$ is antisymmetric. 
The free classical evolution is given by the  {\em Hamilton equations}:
 \begin{align}
   \frac{\dd }{\d 
   t}\phi_0(t,\xi)&=\{\phi_0(t,\xi),H_0(t)\},\quad\phi_0(0,\xi)=\phi(\xi),\\
   \frac{\d }{\d 
   t}\pi_0(t,\xi)&=\{\pi_0(t,\xi),H_0(t)\},\quad\pi_0(0,\xi)=\pi(\xi).\end{align}
%The free evolution is linear: thus $\phi_0(t,\xi)$ and $\pi_0(t,\xi)$ are
%linear combinations of the time zero fields $\phi(\eta),\pi(\eta)$.
%Treating $H_{0\phi\phi}(t)$, $H_{0\phi\pi}(t)$, $H_{0\pi\pi}(t)$ as linear
%operators on the space of functions with the integral kernels given by
%$H_{0,\phi\phi}(t,\xi,\eta)$,
%$H_{0,\phi\pi}(t,\xi,\eta)$,  $H_{0,\pi\pi}(t,\xi,\eta)$,  we can
%rewrite the Hamilton equation as
%\begin{align}
  % \frac{\dd }{\d 
   %t}\phi_0(t)&=H_{0\phi\pi}(t)\phi_0(t)+H_{0\pi\pi}(t)\pi_0(t),\\
   %\frac{\d }{\d 
  %t}\pi_0(t)&=-H_{0\phi\phi}(t)\phi_0(t)-H_{0\phi\pi}(t)\pi_0(t).\end{align}
The field $\phi_0$ satisfies the {\em abstract Klein-Gordon equation}
\begin{align}& K(t,\partial_t)\phi_0(t)=0,
               \end{align}where the
               {\em abstract Klein-Gordon operator} is
               \begin{align}
K(t,\partial_t;\xi,\eta)&=\frac{\dd}{\dd t} g(t;\xi,\eta)\frac{\dd}{\dd t} + b(t;\xi,\eta)\frac{\dd}{\dd t}+\frac{\dd}{\dd t}b(t;\xi,\eta)+k(t;\xi,\eta).
%K(t,\partial_t)&:=\frac{\dd}{\dd t}+H_{0\phi\pi}(t)\Big)
%\Big(\frac{\dd}{\dd t}-H_{0\phi\pi}(t)\Big)+H_{0\phi\phi}(t) H_{0\pi\pi}(t).
\end{align}

After quantization we obtain quantum fields
$\hat\phi(\xi),\hat\pi(\xi)$ satisfying
\begin{align}
  [\hat\phi(\xi),\hat\phi(\eta)]=[\hat\pi(\xi),\hat\pi(\eta)]&=0,\\
 [\hat\phi(\xi),\hat\pi(\eta)]&=\ii\delta(\xi,\eta).
  \end{align}
The quantization of the classical free Hamiltonian is denoted $\hat H_0(t)$:
 \begin{align}\label{quad2}
&\hat H_0(t)\\
 =&\frac12\int\int k(\xi,\eta)\hat\phi(\xi)\hat\phi(\eta)\dd\xi\dd\eta\\
 +\frac12&\int\int g^{-1}(\xi,\eta)\Big(\hat\pi(\xi)-\int b(\xi,\xi')\hat\phi(\xi')\dd\xi'\Big)\Big(\hat\pi(\eta)-\int b(\eta,\eta')\hat\phi(\eta')\dd\eta'\Big)\dd\xi\dd\eta\notag
.\end{align}
Note that above we use  the Weyl quantization, which for an infinite number of
degrees of freedom is often  ill-defined. However the ambiguity is just an additive
constant, which we expect to  drop out in final
expressions. With the help of $\hat H_0(t)$, we define
 the free evolution
\begin{align}\label{quad3}
  U_0(t_+,t_-):=\Texp\Big(-\ii\int_{t_-}^{t_+}\hat H_0(t)\dd t\Big).
  % U(t_+,t_-):=\Texp\Big(-\ii\int_{t_-}^{t_+}\hat H(t)\dd t\Big),
\end{align}

The evolution $U_0$ is an example of a Bogoliubov  evolution.
Therefore, the  freely evolved quantum fields
\begin{align}
  \hat  \phi_0(t,\xi):=&U_0(0,t) \hat  \phi(\xi)U_0(t,0),\\
    \hat  \pi_0(t,\xi):=&U_0(0,t) \hat  \pi(\xi)U_0(t,0),
\end{align}
 are obtained by putting the ``hats'' on the classical fields
$ \phi_0(t,\xi)$, $\pi_0(t,\xi)$.
Their
commutator is proportional to the identity, and defines what can be called
the {\em abstract Pauli-Jordan function}:
\begin{align}
                                        [\hat\phi_0(t,\xi),\hat\phi_0(s,\eta)]&=-\ii
                                                                   G^\PJ(t,\xi;s,\eta)\one.\end{align}
Clearly,
\begin{align}& K(t,\partial_t)\hat\phi_0(t)=0,
               \end{align}
 \subsection{Feynman propagator in canonical formalism}
We choose two Fock representations given by the vacua
$(\Omega_\beta|\cdot\Omega_{\beta})$ and
  $(\Omega_\alpha|\cdot \Omega_\alpha)$. They will serve as the
  ``in-'' and ``out-vacua'' at time $t_-$, resp. $t_+$. At the
  moment they could be
  arbitrary. We will often transport them to  $t=0$ by the free evolution:
\begin{align}
  \Omega_{\beta,0}:=U_0(0,t_-)\Omega_\beta.\label{pert}\\
  \Omega_{\alpha,0}:=U_0(0,t_+)\Omega_\alpha.\label{pert2}
  \end{align}

One can define  their ``Wightman functions'':
\begin{align}
    G_{\beta}^{(+)}(t,\xi;s,\eta) 
  &=\big(\Omega_
    \beta|U_0(t_-,t)\hat\phi(\xi)U_0(t,s)\hat\phi(\eta)U_0(s,t_-)\Omega_{\beta}\big)                                                                                                                                            \label{2point2..}\\
&=
    \big(\Omega_{\beta,0}|\hat\phi_0(t,\xi)\hat\phi_0(s,\eta)\Omega_{\beta,0}\big) 
                                                                                                                                                                                                                                                            ; \label{2point2.}\\  G_{\alpha}^{(+)}(t,\xi;s,\eta) 
  &=\big(\Omega_
    \alpha|U_0(t_+,t)\hat\phi(\xi)U_0(t,s)\hat\phi(\eta)U_0(s,t_+)\Omega_{\alpha}\big)                                                                                                                                            \label{2point2.a}\\
&=
    \big(\Omega_{\alpha,0}|\hat\phi_0(t,\xi)\hat\phi_0(s,\eta)\Omega_{\alpha,0}\big) 
                                                                                                                                                                                                                                                            .\label{2point2.b}\end{align}

                                                                                                                                                                                                                                                          Under                                                                                                                                                                                                                                                       rather                                                                                                                                                                                                                                                weak                                                                                                                                                                                                                                    assumptions one can prove
                                                                                                                                                                                                                                                       \cite{DS22,DGass}
                                                                                                                                                                                                                                                          that
                                                                                                                                                                                                                                                          for each time $t$  the field can be uniquely split as
\begin{align}
  \hat\phi_0(t,\xi)&=\hat\phi_0^\alpha(t,\xi)+\hat\phi_0^\beta(t,\xi),\label{split}\\
  \hat\phi_0^\alpha(t,\xi)^*\Omega_{\alpha,0}&=0,\\
  \hat\phi_0^\beta(t,\xi)\Omega_{\beta,0}&=0.
\end{align}
We define the Feynman propagator
by
\begin{align}                                       \label{commu}
&G_{\alpha,\beta}^\F(t,\xi;s,\eta)\one\\:=&\ii\theta(t-s)
  [\hat\phi_0^\beta(t,\xi), \hat\phi_0^\alpha(s,\eta)]
    +\ii\theta(s-t)[\hat\phi_0^\beta(s,\eta), \hat\phi_0^\alpha(t,\xi)].
\notag
\end{align}
  Note that if we assume that the representations
  given by the states
  $(\Omega_{\beta,0}|\cdot\Omega_{\beta,0})$ and   $(\Omega_{\alpha,0}|\cdot\Omega_{\alpha,0})$
  are equivalent, which implies 
$(\Omega_{\alpha,0}|\Omega_{\beta,0})\neq0$,
then
\beq\label{feynm}
G_{\alpha,\beta}^\F( t,\xi;s,\eta):=\frac{\ii\big(\Omega_{\alpha,0}|\T\big(\hat\phi_0(t,\xi)\hat\phi_0(s,\eta)\big)\Omega_{\beta,0}\big)}{(\Omega_{\alpha,0}|\Omega_{\beta,0})}.\eeq
For nonequivalent representations the right hand side of \eqref{feynm} is ill defined: both
the numerator and denominator are zero. However,  the right hand side
of \eqref{commu} is
well defined also in this case.

The Feynman propagator is a Green function (inverse) of the abstract
Klein-Gordon  operator,
 more precisely:
%In fact, this follows from  \eqref{feynm} by
\begin{align}
  K(t,\partial_t)G_{\alpha,\beta}^\F(t,\xi;s,\eta)=\delta(t,\xi;s,\eta) 
  ,\label{gree1}\\
  K(s,\partial_s)G_{\alpha,\beta}^\F(t,\xi;s,\eta)=\delta(t,\xi;s,\eta) .\label{gree2}
\end{align}
(In \eqref{gree1} we act with the Klein-Gordon operator on the first
pair of arguments of
$G_{\alpha,\beta}^\F$, in \eqref{gree2}  on 
the second.)

\subsection{Feynman diagrams from canonical quantization}
\label{Feynman diagrams from canonical quantization}

Suppose that the full classical Hamiltonian is
  \beq H(t)=H_0(t)+V(t), \eeq 
where $V(t)=V(t,\phi)$ is a polynomial in  $\phi$.
%Anticipating renormalization we  write
%\beq V(t)=\sum_{n=1}^\infty\lambda^n H_n(t),\eeqwhere $H_n(t)$ for $n\geq2$ are `%`counterterms''.We will assume that $H_n(t)$ for $n\geq1$ and$V(t)$ are polynomials in $\phi$.
We also introduce a source term $J(t):=\int\phi(\xi)J(t,\xi)\d\xi$. We will write
\beq V^J(t):=V(t)+J(t).\eeq
%We will assume that both $V(t)$ and $J(t)$ converge sufficiently fast to zero for
%$|t|\to\infty$.

The perturbations $V(t)$ and  $V^J(t)$, are  functions of $\phi$, so that
  there is no order ambiguity in their quantizations $\hat V(t)=V(t,\hat\phi)$ and
  $\hat V^J(t)=V^J(t,\hat\phi)$, which are self-adjoint operators.
  The full dynamics is formally the ``Trotterization'' of $U_0(t_+,t_-)$ and
 the dynamics generated by $\hat V(t)$ and $\hat V^J(t)$, that is,
\begin{align}\label{trotter}
U(t_+,t_-)&=\lim_{n\to\infty}\prod_{j=1}^n U_0(t_j,t_{j-1})\e^{-\ii \frac{T}{n}\hat 
            V(t_{j-1})},\\
  U^J(t_+,t_-)&=\lim_{n\to\infty}\prod_{j=1}^n U_0(t_j,t_{j-1})\e^{-\ii \frac{T}{n}\hat 
            V^J(t_{j-1})},
\end{align}
where
\beq T=t_+-t_-,\quad t_j=t_-+\frac{jT}{n},\label{grows}
\eeq and the index $j$ grows to
the left.

We set 
\begin{align}
Z_{\alpha,\beta}(J,t_+,t_-)&:=\frac{\big(\Omega_{\alpha}|U^J(t_+,t_-)\Omega_{\beta}\big)}
              {\big(\Omega_{\alpha}|U(t_+,t_-)\Omega_{\beta}\big)}.
%               \\ Z(J)=Z(J,+\infty,-\infty)&:=\lim_{t_+,-t_-\to+\infty} Z(J;t_+,t_-).
\end{align}

It is convenient to introduce
the {\em interaction picture dynamics }
\begin{align}
  U_\Int(t_+,t_-)&:=U_0(0,t_+)   U(t_+,t_-)U_0(t_-,0),\\
    U_\Int^J(t_+,t_-)&:=U_0(0,t_+)   U^J(t_+,t_-)U_0(t_-,0)
\end{align}
and the {\em interaction picture Hamiltonians}
%and {\em interaction picture source}
\begin{align}
  \hat 
  V_\Int (t)&=U_0(0,t)\hat V(t)U_0(t,0),\\
 \hat  V_\Int ^J(t)&=U_0(0,t)\hat V^J(t)U_0(t,0),
  %  \hat\phi_\Int(J(t)}&=U_0(0,t)\hat \phi(J(t))U(t,0)
\end{align}
which are given by the same expressions as $\hat V(t)$
and $\hat V^J(t)$ % and $\hat \phi(J(t))$
with $
\hat\phi(\cdot)$ replaced with $\hat\phi_0(t,\cdot)$.
We can write
\begin{align}
U_\Int(t_+,t_-)&=\Texp\Big(-\ii\int_{t_-}^{t_+}\hat V_\Int (t)\dd 
  t\Big),\\
  U_\Int^J(t_+,t_-)&=\Texp\Big(-\ii\int_{t_-}^{t_+}\hat V_\Int ^J(t)\dd t\Big).
\end{align}
%and the above formulas make sense also for $t_-=-\infty$ and $t_+=+\infty$.

We can rewrite
\begin{align}
  \big(\Omega_\alpha|U^J(t_+,t_-)\Omega_\beta\big)&=\big(\Omega_{\alpha,0}|U_\Int^J(t_+,t_-)\Omega_{\beta,0}\big),\\
  \big(\Omega_\alpha|U(t_+,t_-)\Omega_\beta\big)&=\big(\Omega_{\alpha,0}|U_\Int(t_+,t_-)\Omega_{\beta,0}\big),\\
  Z_{\alpha,\beta}(J,t_+,t_-)&=\frac{\big(\Omega_{\alpha,0}|U_\Int^J(t_+,t_-)\Omega_{\beta,0}\big)}{\big(\Omega_{\alpha,0}|U_\Int(t_+,t_-)\Omega_{\beta,0}\big).}
\end{align}

%Note that if we take any vectors $\Psi_\pm$ with a non-zero overlap
%with $\Omega_\pm$, then we expect (by the Riemann-Lebesgue Lemma) that
%\beq \label{Riemann-Lebesgue}
%Z(J):=\lim_{t_+,-t_-\to\pm\infty}\frac{\big(\Psi_+|U^J(t_+,t_-)\Psi_-\big)}
%{\big(\Psi_+|U(t_+,t_-)\Psi_-\big)}.\eeq

We expand both evolutions in the Dyson series
  \begin{align}
  &U_\Int^J(t_+,t_-)\\=&
                  \sum_{n=0}^\infty\frac{(-\ii)^n}{n!}\int_{t_-}^{t_+}\cdots\int_{t_-}^{t_+}
                  \T\big(\hat V_\Int ^J(t_n)\cdots \hat V_\Int ^J(t_1)\big)\dd 
                       t_n\cdots\dd t_1,\\
      &U_\Int(t_+,t_-)\\=&
                  \sum_{n=0}^\infty\frac{(-\ii)^n}{n!}\int_{t_-}^{t_+}\cdots\int_{t_-}^{t_+}
                  \T\big(\hat V_\Int (t_n)\cdots \hat V_\Int (t_1)\big)\dd 
                  t_n\cdots\dd t_1.\end{align}

For each time $t$ we can split the fields  as in \eqref{split}.  We move
                $\hat\phi_0^\beta(t,\cdot)$ to the right, until it is killed when 
                it meets $\Omega_{\beta,0}$.
                 We move 
                $\hat\phi_0^\alpha(t,\cdot)$ to the left, until it is killed when 
                it meets $\Omega_{\alpha,0}$. When we commute them, the term 
                \eqref{commu} arises. We obtain a sum of terms labelled by
                Feynman diagrams, both in
the numerator and denominator.

Each Feynman diagram is a union of connected components, and its
evaluation is the product of their evaluations.
Connected  diagrams in the denominator of
$Z_{\alpha,\beta}(J,t_+,t_-)$ have no source vertices. They cancel
the identical terms in the numerator. Thus we obtain the sum of {\em
  linked diagrams}, that is diagrams, where each connected component
has at least one source vertex, see Fig. 1.

\begin{figure}
\centering 

% Feynman diagrams for phi^4: a term of the numerator of the generating
% function (2 insertions, 3 connected components) and the matching term
% of the denominator (the same 2 insertionless components).
% Requires: \usepackage{tikz}
\tikzset{
  prop/.style={line width=0.7pt},
  vtx/.style={circle,fill=black,inner sep=0pt,minimum size=4.5pt},
  ins/.style={circle,draw,line width=0.7pt,fill=white,inner sep=0pt,minimum size=9pt,
    path picture={\draw[line width=0.6pt]
      (path picture bounding box.south west)--(path picture bounding box.north east)
      (path picture bounding box.north west)--(path picture bounding box.south east);}},
}
\newcommand{\figureeight}[1]{% one vertex, two self-loops
  \begin{scope}[shift={#1}]
    \draw[prop] (0,0) .. controls (-0.9,0.75) and (-0.9,-0.75) .. (0,0);
    \draw[prop] (0,0) .. controls (0.9,0.75) and (0.9,-0.75) .. (0,0);
    \node[vtx] at (0,0) {};
  \end{scope}}
\newcommand{\melon}[1]{% two vertices joined by four lines
  \begin{scope}[shift={#1}]
    \node[vtx] (a) at (0,0) {};
    \node[vtx] (b) at (1.6,0) {};
    \foreach \ang in {60,20,-20,-60} \draw[prop] (a) to[bend left=\ang] (b);
    \node[vtx] at (0,0) {}; \node[vtx] at (1.6,0) {};
  \end{scope}}
\begin{tikzpicture}
  % (a) numerator: linked component + two vacuum bubbles
  \node[ins] (j1) at (0,0) {};
  \node[vtx] (v)  at (1.3,0) {};
  \node[ins] (j2) at (2.6,0) {};
  \draw[prop] (j1)--(v)--(j2);
  \draw[prop] (v) .. controls (0.55,1.15) and (2.05,1.15) .. (v);
  \node[ins] at (0,0) {}; \node[ins] at (2.6,0) {}; \node[vtx] at (1.3,0) {};
  \node[below=3pt] at (0,0) {$x_1$};
  \node[below=3pt] at (2.6,0) {$x_2$};
  \figureeight{(4.3,0)}
  \melon{(6.0,0)}
  \node at (-0.9,0) {(a)};
  % (b) denominator: the same insertionless components
  \begin{scope}[yshift=-2.0cm]
    \figureeight{(4.3,0)}
    \melon{(6.0,0)}
    \node at (-0.9,0) {(b)};
  \end{scope}
\end{tikzpicture}

\caption{Feynman diagrams in $\phi^4$ theory. (a) A term of the numerator of the generating function with two insertions and three connected components. (b) The term of the denominator with the same insertionless components, which cancel.}
\end{figure}
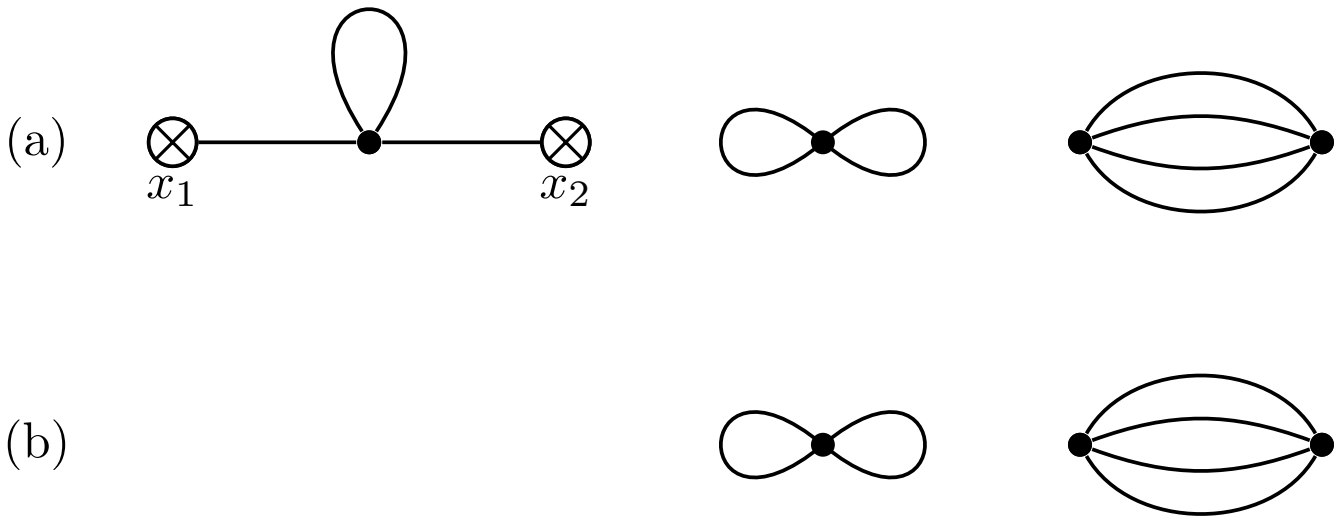

\subsection{Choice of in- and out-vacua}
\label{Choice of in- and out states}

So far, the choice of the in- and out vacua given by
$\Omega_\beta,$ $\Omega_\alpha$ was quite
arbitrary.
In particular, one could choose them so that $\Omega_{\alpha,0}=\Omega_{\beta,0}$, which is what
one does in the in-in formalism.

Assume  for a moment   that the free Hamiltonian is {\em stationary and stable}, that is, $H_0$ does
not depend on $t$, and $H_0>0$ (hence also $\hat H_0>0$). Then one usually assumes that
$\Omega_\alpha=\Omega_\beta$ is the ground state vector of the free
Hamiltonian $\hat H_0$ (so that up to a phase factor it coincides with
$\Omega_{\alpha,0}$ and $\Omega_{\beta,0}$). This is the situation relevant in particular for
the Minkowski space, and hence it is discussed in all textbooks on
QFT.
%Let us note that the perturbation $V(t)$ can be time-dependent.
%(As we mentioned earlier, to define scattering amplitudes for
%time-independent perturbations one needs to pass through some kind of adiabatic
%limit. Thus in intermediate stages of derivation  usually one
%needs to introduce a time-dependent perturbation.)

Another situation where there is
a preferred distinguished choice of in- and out-vacua are
 {\em 
   asymptotically stationary and stable} systems. More precisely,
assume that 
we have a sufficiently fast convergence 
\beq\lim\limits_{t_-\to-\infty}H_0(t_-)=H_{0}^-,\quad
\lim\limits_{t_+\to+\infty}H_0(t_+)=H_{0}^+,\eeq
where $H_0^\pm$ are 
positive. Let $\Omega_\pm$ be the ground states of their
quantizations:\beq\hat H_0^\pm \Omega_\pm=E_\pm\Omega_\pm.\label{asy}\eeq
Assume that
there exist
\begin{align}\Omega_{-,0}&:=\lim_{t_-\to-\infty}\e^{-\ii
                          t_-E_-}U_0(0,t_-)\Omega_-,\\
  \Omega_{+,0}&:=\lim_{t_+\to+\infty}\e^{-\ii t_+E_+}U_0(0,t_+)\Omega_+.
               \end{align}
%We set $\Omega_\beta(0):=\Omega_-(0)$ and
%$\Omega_\beta(0):=\Omega_-(0)$.
               (This is trivially true if   $H_0$ is time-independent for $t$ large).
              
It is both physically and
mathematically natural to consider the generating function between the
vacua $\Omega_-$ and $\Omega_+$:
               \begin{align}
 Z_{+,-}(J,t_+,t_-)&:=
        \frac{\big(\Omega_+|U^J(t_+,t_-)\Omega_-\big)}
                     {\big(\Omega_+|U(t_+,t_-)\Omega_-\big)}\\
                 &=\frac{\big(\Omega_{+,0}|U_\Int^J(t_+,t_-)\Omega_{-,0}\big)}{\big(\Omega_{+,0}|U_\Int(t_+,t_-)\Omega_{-,0}\big)},\\
\label{+-}  Z(J)
                   &:=\lim_{t_+,-t_-\to+\infty}   Z_{+,-}(J,t_+,t_-)\\
                 &=\frac{\big(\Omega_{+,0}|U_\Int^J(+\infty,-\infty)\Omega_{-,0}\big)}{\big(\Omega_{+,0}|U_\Int(+\infty,-\infty)\Omega_{-,0}\big)}
\end{align}
Note that the limit \eqref{+-} exists if
the perturbation $V(t)$ and the source $J(t)$ decay for
$|t|\to\infty$ sufficiently fast.

From the generating function we can compute time-ordered correlation functions:
\begin{align}\label{scatt}
&G\big(t_n,\xi_{n};\dots ;t_1,\xi_{1}\big)
\\
                   :=&\ii^{n}
                      \partial_{J(t_n,\xi_{n})}\cdots \partial_{J(t_1,\xi_1)}
                     Z(J)\Big|_{J=0}
\end{align}
We have for any permutation $\sigma$
\beq G\big(t_n,\xi_{n};\dots ;t_1,\xi_{1}\big)=G\big(t_{\sigma(n)},\xi_{\sigma(n)};\dots ;t_{\sigma(1)},\xi_{\sigma(1)}\big),\eeq
and if $t_n\geq\cdots\geq t_1$, then
\begin{align}&
G\big(t_n,\xi_{n};\dots ;t_1,\xi_{1}\big)\\
=&\notag
\frac{\big(\Omega_{+,0}|    U_\Int(+\infty,t_n)
\hat\phi_0(t_n,\xi_{n})U_\Int(t_n,t_{n-1})\cdots \hat\phi_0(t_1,\xi_{1})U_\Int(t_1,-\infty)\Omega_{-,0}\big)}
{\big(\Omega_{+,0}|   U_\Int(+\infty,-\infty)\Omega_{-,0}\big)}
\end{align}

%When the interaction is present also for $t\to\pm\infty$, then we
%first do the switched interaction, and then try to remove the
%switching---this is usually called the adiabatic limit. The existence
%of the adiabatic limit is
%more difficult to show. It will not be discussed in this paper,  see e.g. \cite{Duch}.

\subsection{Scattering operator in canonical formalism}
\label{Scattering operator in canonical formalism}

We keep the setting of the previous subsection.
It is
convenient to normalize the evolution  by dividing it with the
overlap of the in- and out-vacua:
\beq\label{scatt-op}
\tilde U_\Int(t_+,t_-):=\frac{    U_\Int(t_+,t_-)  }
    {(\Omega_{+,0}|
  U_\Int(t_+,t_-) \Omega_{-,0})}.\eeq
The matrix elements of the
normalized evolution can be expressed in terms of the correlation function \eqref{scatt}:
\begin{align}
&\notag
\big(\hat\phi_0(t_+,\xi_1^+)\cdots
  \hat\phi_0(t_+,\xi_{n^+}^+)\Omega_{+,0}|  \tilde  U_\Int(t_+,t_-)
\hat\phi_0(t_-,\xi_{n^-}^-)\cdots \hat\phi_0(t_-,\xi_{1}^-)\Omega_{-,0}\big)\\
=&G\big(t_+,\xi_1^+;\dots,t_+;\xi_{n^+}^+;t_-,\xi_{n^-}^-;\dots ;t_-,\xi_{1}^-\big).\label{scatt-}
\end{align}

 Assume now that $V(t)$ goes to zero sufficiently fast.
The {\em normalized scattering operator} is defined as
\begin{align}
\tilde
U_\Int(+\infty,-\infty):=&\lim_{\begin{array}{ll}{t_-\to-\infty}\\t_+\to+\infty\end{array}}\tilde U_\Int(t_+,t_-)
  \label{scatt1}\\
=&\frac{\Texp\Big(-\ii\int_{-\infty}^{+\infty}\hat V_\Int (t)\dd 
   t\Big)}
{  \Big (\Omega_{+,0}\Big|\Texp\big(-\ii\int_{-\infty}^{+\infty}\hat V_\Int (t)
   \dd 
  t\big) \Omega_{-,0}\Big)}
  \end{align}
If $V(t)$ is zero outside of $[T_-,T_+]$, then \eqref{scatt-op} does
not depend on $t_-,t_+$ for $t_-<T_-$, $T_+<t_+$. In this case the limit
\eqref{scatt1} exists trivially.
If $\hat V(t)$ goes sufficiently fast to zero as
$|t|\to+\infty$, then $\tilde U_\Int(+\infty,-\infty)$ also exists.

\subsection{LSZ reduction formulas}

We say that   $\mathbb{R}\times\Sigma\ni(t,\xi)\mapsto f(t,\xi)\in\mathbb{C}$ satisfies the abstract Klein-Gordon equation if
\beq K(t,\partial_t)f(t)=0.\eeq
Let $\cW_\KG$ denote the space of solutions of the abstract Klein Gordon equation. Let $f,h\in \cW_\KG$. Then the expression
\begin{align}(f|h)_\KG:=&\ii\int\int \overline{f(t,\xi)}\Big(g(t,\xi,\eta)\dot h(t,\eta)+b(t,\xi,\eta)h(t,\eta)\Big)\dd\xi\dd\eta\\
-\ii\int \int&  \Big(g(t,\eta,\xi)\overline{\dot f(t,\xi)}+b(t,\eta,\xi) \overline{f(t,\xi)}\Big)h(t,\eta)\dd\xi\dd\eta
\end{align}
does not depend on $t$ and defines an (indefinite) Hermitian form on $\cW_\KG$.

Essentially the same computation implies that if $h\in\cW_\KG$, then the field
\begin{align}\hat\phi_0(h)&:=\int\int \hat\phi_0(t,\xi)\Big(g(t,\xi,\eta)\dot h(t,\eta)+b(t,\xi,\eta)h(t,\eta)\Big)\dd\xi\dd\eta\\
-\int \int&  \Big(g(t,\eta,\xi)\dot{\hat \phi}_0(t,\xi)+b(t,\eta,\xi)\hat \phi_0(t,\xi)\Big)h(t,\eta)\dd\xi\dd\eta
\end{align}
is independent of $t\in\mathbb{R}$.
Note that
\beq \phi_0(h)^*=\phi_0(\overline h),\quad [\hat \phi_0(\overline f),\hat \phi_0(h)]=(f|h)_\KG.\eeq

$\cW_\KG$ can be decomposed into a direct sum of  the subspace of incoming solutions and the subspace of outgoing solutions:
\begin{align}\text{$h$ is an incoming solution if}: \hat\phi_0^*(h)\Omega_{+,0}=0;\\
\text{$h$ is an outgoing solution if}: \hat\phi_0(h)\Omega_{-,0}=0.
\end{align}
This follows by the arguments of \cite{DGass}, App. A.
Thus  if $h$ is incoming, then $\phi_0^*(h)$ annihlates the out-vacuum and $\phi_0(h)$ acting on $\Omega_{-,0}$ can be used to describe the in-representation. If $h$ is
outgoing $\phi_0(h)$  annihilates the in-vacuum, and the fields $\phi_0^*(h)$ acting on $\Omega_{+,0}$
can be used to describe the out-representation.

Note that if $h_1,h_2$ are both incoming or outgoing solutions, then 
\beq[\hat\phi_0(h_1),\hat\phi_0(h_2)]=0,\eeq
equivalently, $(\overline{h_1}|h_2)_\KG=0$.

%Now we have two natural representations:
%\begin{align}&\text{the in-representation spanned by}\\
%&\hat\phi_0(h_n)\cdots\hat\phi_0(h_1)\Omega_{-,0},\quad h_1,\dots,h_n\quad\text{incoming},\quad n=0,1,\dots;\notag\\
%&\text{the out-representation spanned by}\\
%&\hat\phi_0^*(h_n)\cdots\hat\phi_0^*(h_1)\Omega_{+,0},\quad h_1,\dots,h_n\quad\text{outgoing}\quad n=0,1,\dots\notag
%\end{align}

Let $h_1^-,\dots,h_{n^-}^-$ be incoming and
 $h_1^+,\dots,h_{n^+}^+$ be outgoing elements of $\cW_\KG$, Assume in addition that the corresponding incoming fields $\hat\phi_0(h_i^-)$ commute with the outgoing ones
 $\hat\phi_0(h_j^+)$. In other words, $(\overline{h_i^-}|h_j^+)_\KG=0$. (Thus we do not consider  "forward scattering amplitudes"). 
 Then one can derive the following formula for the matrix elements of the normalized scattering operator:
\begin{align}&\notag
(-1)^{n_+}\big(\hat\phi_0^*(h_{n^+}^+)\cdots\hat\phi_0^*(h_{1}^+)\Omega_{+,0}|\tilde U_\Int(+\infty,-\infty)
\hat\phi_0(h_{n^-}^-)\cdots\hat\phi_0(h_{1}^-)\Omega_{-,0}\big)\\\notag
=&\int\cdots\int\dd t_{n^+}^+\cdots\dd t_1^+\dd t_{n^-}^-\cdots \dd t_1^-
h_{n^+}^+(t_{n^+}^+)\cdots h_{1}^+(t_1^+)h_{n^-}^-(t_{n^-}^-)\cdots h_{1}^-(t_1^-)
\\&K_{n_+}^+\cdots K_{1}^+K_{n_-}^-\cdots K_{1}^-G( t_{n^+}^+,\cdots, t_1^+,t_{n^-}^-,\cdots, t_1^-).\label{lsz}
\end{align}
In the expression on the right hand side we suppress the variables $\xi$---every time variable $t_j^\pm$ is accompanied with the corresponding
 $\xi_j^\pm$. The abstract Klein-Gordon operators act on the variables with the indicated indices.
 In the context of the Minkowski space \eqref{lsz} is called the {\em Lehmann-Symanzik-Zimmermann reduction formula} \cite{LSZ}. 
\subsection{Action integral}
\label{Action integral}

Consider again a  time-dependent classical Hamiltonian $H(t)=H(t,\phi,\pi)$ (not
necessarily quadratic). Let us recall some basic facts from classical mechanics.

Suppose for any $t$  that we can express $\dot\phi$ in terms of $\phi$
and $\pi$. (The dot denotes the time derivative).
In the standard way
we define the corresponding Lagrangian
\begin{align}
L(t)=L(t,\phi,\dot
\phi)&=\int\dot\phi(\xi)\pi(\xi)\d\xi-H(t).\label{lagra}
\end{align}
To a path $[t_-,t_+]\ni s\mapsto\phi(s)$
we associate the {\em action integral}
\beq
I(t_+,t_-;\phi):=\int_{t_-}^{t_+} L(t,\phi,\dot\phi)\dd t.\eeq

If we fix the initial and final values of $\phi$, that is
$\phi(t_-)=\phi_-$, $\phi(t_+)=\phi_+$ and $[t_-,t_+]\ni
s\mapsto\phi(s)$ is a path,
then the Euler-Lagrange equation
\beq
\frac{\dd}{\dd t}\frac{\partial L}{\partial\dot\phi}=\frac{\partial
  L}{\partial\phi}\eeq
is equivalent to the  principle of stationary action
\beq\partial_\phi I(\phi)=0.\label{ccl}\eeq
Suppose $\phi_\cl$ is a solution \eqref{ccl}. We assume that this solution is %(locally) 
uniquely determined by
$\phi_-,\phi_+$. It will be denoted
$\phi_\cl(s)=\phi_\cl(\phi_+,\phi_-;s)$.
Set
\beq
S(\phi_+,\phi_-):=I\big(\phi_\cl(\phi_+,\phi_-)\big). \label{gener}\eeq
Then $S$ is the generating function of the transformation
$(\phi_-,\pi_-)\to (\phi_+,\pi_+)$, that is
\begin{align}&\partial_{\phi_-}S(\phi_+,\phi_-)=-\pi_-,\quad
\partial_{\phi_+}S(\phi_+,\phi_-)=\pi_+,\\
\text{where}\ & \pi_-:=\pi_\cl(t_-),\quad\pi_+:=\pi_\cl(t_+).\end{align}

\subsection{Free dynamics as a path integral}

We go back to the quadratic time-dependent Hamiltonian $H_0(t)$ \eqref{quad1},
whose Weyl quantization is denoted $\hat H_0(t)$
\eqref{quad2}. It generates the free evolution $U_0(t_+,t_-)$
\eqref{quad3}. For a finite number of degrees of freedom we can use
the Schr\"odinger representation on $L^2(\mathbb{R}^d)$, on which
$\hat\phi$ is diagonal and $\hat\pi=\frac{\dd}{\ii\dd\phi}$. It is well-known \cite{DeGe} that the integral
kernel of $U_0(t_+,t_-)$  in
this representation can be explicitly computed:
\beq
U_0(t_+,t_-;\phi_+,\phi_-)=(2\pi)^{-\frac{d}{2}}\sqrt{\det\ii\partial_{\phi_+}\partial_{\phi_-}
  S_0}\e^{\ii S_0(\phi_+,\phi_-)}.\label{quad4}\eeq
where $S_0(\phi_+,\phi_-)$ denotes the generating function of the transformation for the free dynamics,
see \eqref{gener}.
Note that
\begin{align}\label{actio}
    S_0(\phi_+,\phi_-)&=I_0(\phi_\cl(\phi_+,\phi_-))\\
  I_0(\phi)  &=\int_{t_-}^{t_+}L_0(t,\phi,\dot\phi)\d t,
\end{align}
where $L_0(t)$ is the Lagrangian obtained from the quadratic Hamiltonian
$H_0(t)$ \eqref{quad1}, as in \eqref{lagra}:
\begin{align}
&L_0(t)=L_0(t,\phi,\dot
\phi)=\int\dot\phi(\xi)\pi(\xi)\d\xi-H_0(t).\label{lagra0}\\
&=\int\int \Big(\frac12g(\xi,\eta)\dot\phi(\xi)\dot\phi(\eta)+
 b(\xi,\eta)\dot\phi(\xi)\phi(\eta)-\frac12k(\xi,\eta)\phi(\xi)\phi(\eta)
\Big) \dd\xi\dd\eta.\notag
\end{align}
(We suppressed the variable $t$ on the right hand side)
 Note that $L_0(t)$ is also quadratic.

Let us now make a heuristic derivation of a path integral representation for quadratic dynamics, in the spirit of Fresnel integrals of Subsect.
 \ref{Fresnel
   integrals and Feynman diagrams}.
 $I_0$ is a quadratic form on the
space of paths, that is, functions $[t_-,t_+]\ni s\mapsto\phi(s)$.
Using first \eqref{actio}, and then  \eqref{saddle2}, we can formally rewrite \eqref{quad4}
  as
  \begin{align}
    C_0\e^{\ii I_0(\phi_\cl(\phi_+,\phi_-))}=C_1\int\e^{\ii I_0(\phi)}\underset {\phi_+,\phi_-}\cD\phi
  \end{align}
where $\underset {\phi_+,\phi_-}\cD\phi$ is formally the Lebesgue
measure on the paths $[t_-,t_+]$ such that $\phi(t_-)=\phi_-$ and
  $\phi(t_+)=\phi_+$. 
  Here $C_0$ and $C_1$ are constants that contain appropriate determinants, which will
drop out in the end.
Thus we obtain a formal representation of the free dynamics in terms
of path integrals:

\begin{align}\label{evol}
&U_0(t_+,t_-;\phi_+,\phi_-)\\
%=&C\int\int\exp\Bigg(\ii\int_{t_-}^{t_+}\big(\dot \phi(t)\pi(t)-H_0\big(t,\phi(t),\pi(t)\big)\big)\dd
  %t\Bigg)\underset{\begin{array}{c}\phi(t_+)=\phi_+,\\
    %                 \phi(t_-)=\phi_-\end{array}}{\cD\phi}\cD\pi\\
  =&C_1
     \int\exp\Bigg(\ii\int_{t_-}^{t_+}L_0\big(t,\phi(t),\dot\phi(t)\big)\dd
  t\Bigg) \underset {\phi_+,\phi_-}\cD\phi.
\end{align}

\subsection{Full dynamics as a path integral}
\label{Full dynamics as a path integral}

As already mentioned, to obtain the full dynamics we "Trotterize" the
free dynamics and the perturbation, as in \eqref{trotter}. On the level of the integral
kernel we obtain
\begin{align}&U(t_+,t_-;\phi_+,\phi_-)\\
=&\lim_{n\to\infty}  \int\cdots\int \prod_{j=1}^n
  U_0(t_{j},t_{j-1})(\phi_j,\phi_{j-1}) \exp\Big(-\ii\frac{T}{n}
  V(t_{j-1},\phi_{j-1})
  \Big)\\&\quad\dd\phi_{n-1}\cdots\dd\phi_1\Big|_{\begin{array}{c}\phi_+=\phi_n,\\\phi_-=\phi_0.\end{array}},\label{grows1}\end{align}
where we use the notation of \eqref{grows}.
Applying the formula \eqref{evol} to each interval $[t_{j-1},t_j]$,
the expression under the limit in \eqref{grows1} is
\begin{align}=& C \int\exp
                \Big(\ii\int_{t_-}^{t_+}L_0(t,\phi(t),\dot\phi(t))\dd t
-\ii\frac{T}{n}
\sum_{j=1}^n  V(t_{j-1},\phi(t_{j-1}))
                \Big)
\underset {\phi_+,\phi_-}\cD\phi,\end{align}
where $C$ is an appropriate constant.
In the limit $n\to\infty$ we obtain formally the path integral representation of the full dynamics:
\begin{align}
&U(t_+,t_-)(\phi_+,\phi_-)\\
  =&C
     \int\exp\Bigg(\ii\int_{t_-}^{t_+}L\big(t,\phi(t),\dot\phi(t)\big)\dd
  t\Bigg) \underset {\phi_+,\phi_-}\cD\phi,\label{grows2}
\end{align}
where
\beq L(t,\phi(t),\dot\phi(t))=
L_0(t,\phi(t),\dot\phi(t))-V(t,\phi(t)).\eeq

For brevity, we will write
%$\underset {\phi_+,\phi_-}\cD\phi$ for $\underset{\begin{array}{c}\phi(t_+)=\phi_+,\\
  %                                                                             \phi(t_-)=\phi_-\end{array}}{\cD\phi}$                                                                          and
                                                                           \beq
                                                                           L^J(t,\phi(t),\dot\phi(t))\quad\text{for
                                                                           }\quad
                                                                           L\big(t,\phi(t),\dot\phi(t)\big)-J(t,\phi(t))\eeq
We have an identity analogous to \eqref{grows2}, where the constant
$C$ is the same:
\begin{align}
&U^J(t_+,t_-)(\phi_+,\phi_-)\\
  =&C
     \int\exp\Bigg(\ii\int_{t_-}^{t_+}L^J\big(t,\phi(t),\dot\phi(t)\big)\dd
  t\Bigg) \underset {\phi_+,\phi_-}\cD\phi,\label{grows3}
\end{align}

Choose vacuum states $\Omega_\alpha$ and $\Omega_\beta$ at times
$t_+$, $t_-$. If the dimension is finite, they are given by
\begin{align}
  \label{void}
\Omega_\alpha(\phi) 
  :=\pi^{-\frac{d}{4}}(\det\nu_\alpha)^{\frac12}\e^{-\frac12\phi\cdot\nu_\alpha^2\phi}=C_\alpha \e^{-\frac12\phi\cdot\nu_\alpha^2\phi},\\
    \label{void1}
\Omega_\beta(\phi) 
:=\pi^{-\frac{d}{4}}(\det\nu_\beta)^{\frac12}\e^{-\frac12\phi\cdot\nu_\beta^2\phi}=C_\beta \e^{-\frac12\phi\cdot\nu_\beta^2\phi}.
\end{align}
The integral kernels can be used to compute the vacuum expectation
values:
\begin{align}\label{z-j}
  &(\Omega_\alpha|U^J(t_+,t_-)\Omega_\beta)
  \\=&C_\alpha C_\beta C\int \dd\phi(t_+)\dd\phi(t_-)\underset {\phi_+,\phi_-}\cD\phi\,\\
  &
     \exp\Big(-\frac12\phi(t_+)\cdot\overline{\nu_\alpha^2}\phi(t_+)+\ii\int_{t_-}^{t_+}L^J\big(t,\phi(t),\dot\phi(t)\big)\dd 
     t-\frac12\phi(t_-)\cdot\nu_\beta^2\phi(t_-)
     \Big)
\notag\end{align}
\begin{align}\label{z-z}
  &(\Omega_\alpha|U(t_+,t_-)\Omega_\beta)
  \\=&C_\alpha C_\beta C\int \dd\phi(t_+)\dd\phi(t_-)\underset {\phi_+,\phi_-}\cD\phi\,\\
  &
     \exp\Big(-\frac12\phi(t_+)\cdot\overline{\nu_\alpha^2}\phi(t_+)+\ii\int_{t_-}^{t_+}L\big(t,\phi(t),\dot\phi(t)\big)\dd 
     t-\frac12\phi(t_-)\cdot\nu_\beta^2\phi(t_-)
     \Big)
\notag\end{align}
Set
\beq
\cD\phi=\dd\phi(t_+)\dd\phi(t_-)\underset {\phi_+,\phi_-}\cD\phi\,\eeq
to be the formal ``Lebesgue measure'' over paths without specifying the
intial and final value. In the ratio
of \eqref{z-j} and \eqref{z-z} the constants $C_\alpha, C_\beta, C$ are
the same and cancel:
\begin{align}
  &Z(J,t_+,t_-)=\frac{(\Omega_\alpha|U^J(t_+,t_-)\Omega_\beta)}{(\Omega_\alpha|U(t_+,t_-)\Omega_\beta)}
  \\[3ex]
  =&\frac{\displaystyle{\int}
     \exp\Big(-\frac12\phi(t_+)\cdot\overline{\nu_\alpha^2}\phi(t_+)+\ii\int_{t_-}^{t_+}L^J\big(t,\phi(t),\dot\phi(t)\big)\dd 
     t-\frac12\phi(t_-)\cdot\nu_\beta^2\phi(t_-) 
     \Big)\cD\phi}
{\displaystyle{\int}
    \exp\Big(-\frac12\phi(t_+)\cdot\overline{\nu_\alpha^2}\phi(t_+)+\ii\int_{t_-}^{t_+}L\big(t,\phi(t),\dot\phi(t)\big)\dd 
  t -\frac12\phi(t_-)\cdot\nu_\beta^2\phi(t_-)\Big)\cD\phi}
\notag\end{align}
This formula can be used rigorously as follows:
The free part of the action together
with the terms coming from $\Omega_\alpha,\Omega_\beta$, which are
also quadratic, that is
\beq
\frac\ii2\phi(t_+)\cdot\overline{\nu_\alpha^2}\phi(t_+)+\int_{t_-}^{t_+}L_0\big(t,\phi(t),\dot\phi(t)\big)\dd 
  t +\frac\ii2\phi(t_-)\cdot\nu_\beta^2\phi(t_-),\eeq
can
be interpreted as
a quadratic form given by an appropriate (non-self-adjoint) differential operator. Its
boundary conditions are fixed by the terms involving $\nu_\alpha$ and
$\nu_\beta$.
They give rise to the main part of a Fresnel integral. Expanding
$V(t)$ and $J(t)$ we obtain Feynman diagrams following the formalism
of perturbed 
Fresnel integrals of
Subsect. \ref{Fresnel integrals and Feynman diagrams}.

 Assume now that $V(t)$ and $J(t)$ go to zero sufficiently fast and
 the free Hamiltonian is asymptotically stable and stationary, as
 described  in Subsect. \ref{Choice of in- and out states}.  $\Omega_{\alpha/\beta}$ are chosen to
 be $\Omega_\pm$, the  ground
 states of the asymptotic Hamiltonians $\hat H_0^\pm$, see \eqref{asy}.
When we go with $t_+,-t_- $ to $+\infty$, then one can expect that the
operator corresponding to the quadratic term is essentially
self-adjoint on functions of  compact temporal support, so that it does not need
boundary conditions, and the path integral expression has an
unambiguous meaning without the boundary terms, which
go away to $\pm\infty$ and can be dropped \cite{DS22}, Sec. 5.7.
 Thus
\begin{align}
  &Z(J)=\lim_{t_+,-t_-\to+\infty}Z_{+-}(J,t_+,t_-)
  \\
  =&\frac{
    {\displaystyle \int}\exp\Big(\ii\int_{-\infty}^{+\infty} L^J\big(t,\phi(t),\dot\phi(t)\big)\dd 
  t\Big)\cD\phi}
{
     {\displaystyle\int}\exp\Big(\ii\int_{-\infty}^{+\infty}L\big(t,\phi(t),\dot\phi(t)\big)\dd 
  t\Big)\cD\phi}.
\end{align}
This formula is used in many works on quantum fields. It encodes in a rigorous way an algorithm 
to compute  the generating function as a formal power series with terms labeled with Feynman diagrams.
\section{Propagators on curved spacetimes}
\label{Propagators on curved spacetimes}
\init

In this section we develop the theory of the Klein-Gordon equation on various kinds of globally hyperbolic spaces. 
A large part of concepts discussed here are motivated by Quantum Field Theory, however we will not use physics language in this section. Essentially all the material presented here comes from our two papers with Ga\ss: mostly from  \cite{DGass}, and the subsection 
\ref{Poincar\'e{} patch of deSitter space} from \cite{DGass2}.

\subsection{Green functions on Riemannian manifolds}

Our main topic are propagators of the Klein-Gordon equation on  {\em Lorentzian}
manifolds.
It is however helpful to start with 
a few words about Green functions on {\em Riemannian} manifolds, which are
 useful in the Euclidean approach to Quantum Field Theory.

Consider  a  Riemannian manifold   $M$  of dimension $d$ with 
metric 
$g_{\mu\nu}$. 
Define the {\em Laplace-Beltrami operator}
\begin{align}
\label{laplace}
\Delta:=   |g|^{-\frac12} \partial_\mu|g|^{\frac12} g^{\mu\nu}
\partial_\nu .
\end{align}
Using  the natural measure on $M$
\begin{equation}
   \dd\Vol(x):=
  \sqrt{|g|(x)}\dd x,\end{equation}
where $|g|(x)$ denotes the  determinant of $g_{\mu\nu}(x)$,
 we  define the Hilbert space $L^2(M)$.

As is well known, if $M$ is {\em geodesically complete},  then  $-\Delta$ is
essentially self-adjoint on  $C_\mathrm{c}^\infty(M)$ and defines a
positive operator. For a scalar potential $Y(x)\geq c>0$ the operator
 $-\Delta+Y(x)$
 is invertible and we can define its inverse on $L^2(M)$
 \beq G:=(-\Delta+Y(x))^{-1}.\eeq
 The integral kernel of $G$, denoted $G(x,y)$, is often called the {\em Green function of
 the operator $-\Delta+Y$}, or {\em of the equation
 $(-\Delta+Y)\zeta=f$}.
Thus $G(x,y)$ satisfies the identity
\beq
\big(f_1|(-\Delta+Y(x))^{-1}f_2\big)=\int\int\overline{f_1(x)}G(x,y)f_2(y)\dd
\Vol(x)\dd \Vol(y),\eeq
and the distributional equations
\begin{align}
  (-\Delta_{x}+Y(x)) G(x,y)
&  = \delta(x,y)= (-\Delta_{y}+Y(y)) G(x,y),
\end{align}
where $\delta(x,y)$ denotes the integral kernel of the identity.

In the presence of boundaries, essential self-adjointness may
fail. However, setting appropriate boundary conditions we can usually guarantee that
$-\Delta+Y(x)$ is invertible, so that  its Green function is
well-defined again.

\subsection{Propagators of Klein-Gordon equation}

Starting from now, we consider a manifold $M$ equipped with a
metric 
$g_{\mu\nu}$, which is Lorentzian (with the signature ``mostly pluses'').
$|g|(x)$ will now denote the absolute value of the determinant of
$g_{\mu\nu}(x)$.
$\d\Vol(x)=\sqrt{|g|(x)}\dd x$ is still a natural measure on $M$.
The operator defined by the same formula as $\Delta$ 
\begin{align}
\label{klein}
\Box:=   |g|^{-\frac12} \partial_\mu|g|^{\frac12} g^{\mu\nu}
\partial_\nu 
\end{align}
is now
called the   {\em d'Alembertian} (or  the {\em wave operator}).
We will usually perturb it  by
a real {\em scalar potential} $Y(x)$, e.g.  $Y(x)=m^2$.
The  {\em Klein-Gordon operator}
\beq -\Box+Y(x)\eeq
almost never has a bounded inverse. Nevertheless, it often possesses
many Green functions. We will discuss propagators on various
Lorentzian manifolds, following  mostly \cite{DGass}.

To be precise, 
a {\em Green function}, resp. {\em bisolution} of the Klein-Gordon
equation is a distribution $G^\bullet$ on $M\times M$ satisfying
\begin{align}
  (-\square_{x}+Y(x)) G^\bullet(x,y)
&  = \delta(x,y)= (-\square_{y}+Y(y)) G^\bullet(x,y),\\
  (-\square_{x}+Y(x)) G^\bullet(x,y)
  &= 0= (-\square_{y}+Y(y)) G^\bullet(x,y).
\end{align}

\subsection{Off-shell setting.}

Consider the Hilbert space $L^2(M)$.
It is clear that  $-\Box+Y(x)$ is a Hermitian (symmetric) 
operator on on $C_\mathrm{c}^\infty(M)$ in the sense of $L^2(M)$. Suppose that it is {\em essentially 
self-adjoint}. Then its spectrum is
contained in $\mathbb{R}$ and for $z\not\in\mathbb{R}$ the resolvent
$(-\Box+Y(x)-z)^{-1}$ is well defined.
We will denote its integral kernel by
$(-\Box+Y(x)-z)^{-1}(x,y)$. Following \cite{DGass}, Sec. 3.6, let us
define the {\em operator-theoretic} 
{\em Feynman} and 
 {\em  anti-Feynman propagator} by the distributional limits (provided
 they exist):
\begin{align}
  G_\op^\F(x,y)&:=\lim_{\epsilon\searrow0}\frac{1}{(-\Box+Y(x)-\ii\epsilon)}(x,y),\\
  G_\op^{\overline\F}(x,y)&:=\lim_{\epsilon\searrow0}\frac{1}{(-\Box+Y(x)+\ii\epsilon)}(x,y).
\end{align}
Later we will introduce other Green functions
also called a {\em Feynman} and  {\em  anti-Feynman
  propagator}. The adjective {\em operator-theoretic} indicates that it
is obtained from the self-adjoint realization of $-\Box+Y(x)$ on the space $L^2(M)$.

If $M$ has
{\em boundaries},  essential self-adjointness is usually destroyed.
For boundaries at spatial infinity one may try to rescue the
self-adjointness by setting boundary conditions there.
In  the so-called
{\em slab geometry}, where the time has a beginning and an end,
 to define  physically useful Feynman propagators we need to fix
non-self-adjoint initial and final conditions at both spacelike
boundaries, which makes the Klein-Gordon operator invertible, see   \cite{DS22}, Sec. 5.6.

We will also see that the operator-theoretic Feynman propagator is
nonphysical on  de~Sitter space, see \cite{DGass}, Sec.6, and also Sec.
\ref{Global patch of de Sitter space} of this paper.

Nevertheless, there are many situations where the operator-theoretic 
Feynman propagator is well-defined and the most physical. This is true
in the asymptotically stable stationary case, see  
\cite{DS22}, Sec. 5.7,  and Sec. 
\ref{Asymptotically stationary stable  spacetimes.} of this paper.
As we will see later, it is in particular well motivated by the {\em path 
  integral} formalism, see Sec. 
\ref{Path integrals.}.

\subsection{On-shell setting}
\label{On-shell setting}

Assume that $M$ is {\em globally hyperbolic}.
  Let $\cW_\sc$ denote the space of smooth, {\em space-compact} solutions to the
Klein-Gordon equation.
(A function is called space-compact if it is supported in the causal 
shadow of a compact set).

For $\zeta,\xi\in\cW_\sc$, set \begin{align}
\overline{\zeta(x)} \lrnb_\mu \xi(x): =
 \overline{\zeta(x)} \nabla_\mu \xi(x)- \big(\nabla_\mu \overline{\zeta(x)} \big) \xi(x) 
. 
\end{align}
Then {\em  the Klein-Gordon
charge}
\begin{align}
 (\zeta|\xi)_\KG := \ii \int_\Sigma \overline{\zeta(x)} \lrnb_\mu \xi(x)
 \dd\Sigma^\mu(x)
\end{align}
does not depend on the choice of the Cauchy surface $\Sigma$.

The Klein-Gordon charge  is not positive definite. We can usually
extend the space $\cW_\sc$ to a larger space, denoted $\cW_\KG$, which
admits an orthogonal decomposition into two complete subspaces, one
with positive, the other with negative $(\cdot|\cdot)_\KG$:
\begin{align}
 \cW_\KG =\cZ_\alpha^{(+)}\oplus \cZ_\alpha^{(-)},
 \quad \cZ_\alpha^{(+)}=\bar{\cZ_\alpha^{(-)}}.
\end{align}
It will be called a {\em fundamental decomposition}.

Thus
$\big(\cW_\KG,(\cdot|\cdot)_\KG\big)$ is a {\em Krein space}
\cite{Bognar,AzizovIokhvidov}, and also  \cite{DS22,DGass}--a space with a
Hilbertizable topology, and a
sesquilinear form, which admits a fundamental decomposition.

(In the literature one often sees 
the real version of $\cW_\KG$ equipped with the {\em symplectic form}
$\mathrm{Im}(\cdot|\cdot)_\KG$.)

 Every bisolution $C(x,y)$  of the Klein-Gordon equation
 defines a linear operator $C$ on $\cW_\KG$  via\begin{align}\label{rete}
  C\zeta(x) :=\ii \int_\Sigma C(x,y) \lrnb_{y^\mu }\zeta(y)
  \dd\Sigma^\mu(y).
\end{align} We call the distribution $C(x,y) $ the  
{\em Klein-Gordon kernel } of $C$.
(Note that the expression \eqref{rete} is problematic,
because it involves a restriction of the distribution $C(x,y)$ to a
hypersurface $y\in\Sigma$. One can deal with this by smearing the
surface, as described in \cite{DGass}.)

The {\em  Pauli-Jordan propagator},  also called the
{\em commutator function}, can be defined
as the Klein-Gordon kernel of $\ii \one$. We denote
it by $G^\PJ(x,y)$. It has a causal support.

The {\em retarded} and
{\em advanced propagators} are the unique Green functions of the
Klein-Gordon operator supported in the future, resp. in the
past. Their constructions are well-known in the literature,
e.g. \cite{bar}. They 
can be, at least heuristically, computed from the Pauli-Jordan
propagator by
\begin{align}G^\vee(x,y)&:=G^\PJ(x,y)\theta(x^0-y^0),\label{illegal1}\\
  G^\wedge(x,y)&:=-G^\PJ(x,y)\theta(-x^0+y^0).\label{illegal2}\end{align}

One can object to \eqref{illegal1} and \eqref{illegal2} saying that they involve  a multiplication of a distribution by a discontinuous function. Fortunately, $G^\vee$ and $G^\wedge$ can be rigorously constructed independently, and then 
we can set
\beq
G^\PJ=G^\vee-  G^\wedge.\label{paulijordan}\eeq

Let $\Pi_\alpha^{(+)}$, $\Pi_\alpha^{(-)}$ be the pair of projections
on $\cW_\KG$ associated
with a fundamental decomposition
\[ \cW_\KG =\cZ_\alpha^{(+)}\oplus \cZ_\alpha^{(-)}.\]
 $G_\alpha^{(+)}(x,y)$,
$G_\alpha^{(-)}(x,y)$ are defined as the Klein-Gordon kernels of 
$\Pi_\alpha^{(+)}$, $-\Pi_\alpha^{(-)}$. They are
bisolutions satisfying
\begin{align}
  \int \overline{f(x)}G_\alpha^{(\pm)}(x,y)f(y)&\dd\Vol( x)\dd \Vol(y)\geq0,
  \label{wight1}\\
\ii\big(  G_\alpha^{(+)}-  G_\alpha^{(-)}\big)&=G^\PJ(x,y).
                        \label{wight2}              \end{align}
                                      They are sometimes
                                      called {\em Wightman} and {\em
                                        anti-Wightman 2-point
                                        functions}.
$                                  G_\alpha^{(+)}$ can be used as
the 2-point function of a Fock state
$(\Omega_\alpha|\cdot\Omega_\alpha)$, see \eqref{2point2}. Hence it is often called a
{\em state}.

Let $\cW_\KG =\cZ_\alpha^{(+)}\oplus \cZ_\alpha^{(-)}=\cZ_\beta^{(+)}\oplus \cZ_\beta^{(-)}$
be two fundamental decompositions. It is a general property of Krein
spaces that 
\begin{align}
  \cW_\KG &=\cZ_\beta^{(+)}\oplus
           \cZ_\alpha^{(-)}.
\end{align} is a (possibly, non-orthogonal) direct sum decomposition
\cite{Bognar}, see also \cite{DS22,DGass}.
Therefore, we can define projections $\Pi_{\alpha,\beta}^{(+)}$, 
$\Pi_{\alpha,\beta}^{(-)}$ corresponding to this decomposition.
We will denote by
 $G_{\alpha,\beta}^{(+)}(x,y)$, 
$G_{\alpha,\beta}^{(-)}(x,y)$ the Klein-Gordon kernels of
$\Pi_{\alpha,\beta}^{(+)}$ and
$-\Pi_{\alpha,\beta}^{(-)}$, resp.
They  serve as the {\em two-point functions between the vacuum
  $\alpha$ and $\beta$}.

It is also important to introduce the {\em $\beta{-}\alpha$ Feynman and
anti-Feynman propagators}:
\begin{align}\label{feyny}
  G_{\alpha,\beta}^\F &=  \ii\theta(x^0-y^0) G_{\alpha,\beta}^{(+)}+ \ii\theta(y^0-x^0) G_{\alpha,\beta}^{(-)},
\\
  G_{\alpha,\beta}^{\overline{\F}} &=
-\ii\theta(x^0-y^0) G_{\alpha,\beta}^{(-)}-\ii\theta(y^0-x^0) G_{\alpha,\beta}^{(+)}.
\end{align}
They form a family of Green functions of the Klein-Gordon equation.
Later we will see that the operator-theoretic Feynman propagator is  
often an  
$\beta{-}\alpha$ Feynman propagator for special $\beta,\alpha$.  

(Note the reverse order of $\alpha$ and $\beta$ in the name and in the
notation. In the name, following the common usage, we use the
chronological order, hence $\beta{-}\alpha$. In the notation, time flows from the 
left to the right, hence $\alpha,\beta$).

            \subsection{Hadamard condition}

%In the literature one often underlines the so-called {\em Hadamard 
  %condition} as the criterion for physically acceptable states.

There are many fundamental decompositions of the space $\cW_\KG$, and
each defines a certain Fock state on the algebra of fields. However,
not all of them are suitable as vacuum states of a physical theory.

In the Minkowski space the usual vacuum is  defined by assuming
the Poincar\'e{} invariance and the positivity of the Hamiltonian.
In reality, only the positivity of the Hamiltonian
and the stationarity are needed to fix this vacuum.

On generic spacetimes one does not have a Killing vector field which
can be used to distinguish a state. However, there is a class of
states with 2-point functions whose singular parts are given by the
so-called Hadamard ansatz, going back to \cite{hadamard,leray}. They  are called Hadamard states, and are
believed to be relevant physically.

In \cite{Radzikowski} an alternative equivalent definition of Hadamard
states was found. It is commonly regarded as much more elegant than
the original one. It is based on the localization of the wave front set of the 2-point function.

We will 
not define or discuss this condition in detail in this paper.  This does not mean that we think that this condition is 
not important. However, it is well discussed in many excellent 
sources e.g. \cite{BF,Rejzner,Gerard}, and the space of our note is limited.

It is good to know that there are important situations where the 
Hadamard condition is automatically satisfied (in- and out-states on asymptotically stable
and stationary spacetimes, see Sec.
\ref{Asymptotically stationary stable spacetimes.}).
Some of these situations will be described in the following discussion. Sometimes the Hadamard property
unexpectedly fails
(e.g. in- and out-states on de Sitter spaces, see Sec.
\ref{Global patch of de Sitter space}).

   \subsection{Stationary stable spacetimes.}

Let us now review propagators in the context of various classes of spacetimes and Klein-Gordon
operators. The easiest model of 
Quantum Field Theory is a massive scalar particle on the Minkowski
space of any dimension $\mathbb{R}^{1,d-1}$. Various propagators (in
the physical case $d=4$) are described in many classical texts,
including  Appendix 2 of Bogoliubov--Shirkov
\cite{bogoliubov} and Appendix C of Bjorken--Drell \cite{bjorken}, see
also \cite{DeSi}.

It is a well-known fact,  \cite{Dim1,DS18,DGass},     that almost the same theory of propagators
applies for a general {\em stationary} Klein-Gordon operator.

Let us be more precise.
Assume that $g_{\mu\nu}$ and $Y$ are {\em stationary},
      i.e. they do not depend on time, we
      can write $M=\mathbb{R}\times\Sigma$, where $\Sigma$ is a
      complete Riemannian manifold,
 and $\partial_t$ is timelike.
      It is easy to show that the
      Klein-Gordon operator is essentially self-adjoint on 
      $C_{\mathrm{c}}^\infty(M)$
      in the sense of $L^2(M)$ and
      $      G_\op^\F(x,y)$ is usually well defined \cite{DS18}.
      
      Assume in 
      addition  the {\em stability} condition:
      $Y\geq0$ and the absence of zero modes.       
The evolution of the Cauchy data on $\{t\}\times\Sigma$ is given by a
group $\e^{-\ii tB}$, where $B$ is self-adjoint in an appropriate
scalar product on $\cW_\KG$.
Let      $\Pi^{(+)}$, $\Pi^{(-)}$  be the projections onto
the positive/negative parts of the spectrum of $B$. They define a
fundamental decomposition of $\cW_\KG$.
This leads to the corresponding 2-point
function $G_0^{(+)}(x,y)$ and
the  Feynman propagator, which %$G_0^\F(x,y)$. It
coincides with the operator-theoretic one:
\[G_\op^\F(x,y)=  G_0^\F(x,y).\]

%      Then it is natural to choose for state $(\Omega|\cdot\Omega)$
  %    (both in and out) the
    %  Klein-Gordon kernel of       $\Pi^{(+)}$.
      %We have
     % \[G_\op^\F(x,y)=  (\Omega|T(\hat\phi(x) \hat\phi(y))        \Omega).\]
The Hadamard condition is trivially satisfied.

\subsection{Asymptotically stationary stable spacetimes.}
\label{Asymptotically stationary stable spacetimes.}

Following \cite{DS22}, we still assume that $M=\mathbb{R}\times\Sigma$. We also suppose that
$M\ni(t,\vec x)\mapsto g_{\mu\nu}(t,\vec x),Y(t,\vec x)$ have limits 
$g_{\pm,\mu\nu}(\vec x)$, $Y_\pm(\vec x)$
as $t\to\pm\infty$.
We assume that $g_{\pm,\mu\nu}$ is Riemannian on $\Sigma$ and timelike
on $\partial_t$,  $Y_\pm\geq0$ and there are no zero modes at $t=\pm\infty$.

The evolution of the Cauchy data on $\{t\}\times\Sigma$  is given by a time-dependent
operator $B(t)$ which possesses limits
\[B_\pm:=\lim_{t\to\pm\infty}B(t).\]    Let $\Pi_\pm^{(+)}$   be the projections onto
the positive part of the spectrum of $B_\pm$. We introduce
the  corresponding {\em in-state} $G_-^{(+)}(x,y)$ and
the {\em out-state} $G_+^{(+)}(x,y)$.

       By a theorem of  G\'erard and Wrochna \cite{GW17,GW19} they are Hadamard.

As in \eqref{feyny}, one can also introduce the 
corresponding Feynman propagators, among which physically the most 
important is the in-out Feynman propagator
$G_{+-}^\F(x,y)$.
       
       One can conjecture \cite{DS22} that the Klein-Gordon operator is essentially
       self-adjoint for a large class of asymptotically stationary
       spacetimes, so that the operator-theoretic Feynman propagator
       $G_\op^\F(x,y)$
       is well-defined.
      Heuristic arguments show that the
       operator-theoretic and in-out Feynman propagators coincide:
       \[G_\op^\F(x,y)=G_{+-}^\F(x,y).\]

       These conjectures have been proven for a class of
      asymptotically Minkowskian spacetimes by  Vasy \cite{V20} and
        Nakamura-Taira \cite{NT23,NT23_2,Ta}. See also \cite{kaminski}.

\subsection{Friedmann-Lemaître-Robertson-Walker spacetimes}
Consider a manifold
$M= \mathbb{R}\times\Sigma$, with the line element
$
\dd s^2 = - \dd t^2 + a(t)^2 \dd \Sigma^2.$
Such spacetimes are often called Friedmann-Lemaître-Robertson-Walker
(FLRW) spacetimes, and commonly serve as a model of universe in the physics
literature.
Let us sketch the operator approach to such spacetimes, following \cite{DGass}.

The Klein-Gordon operator is
\beq
 -\square_g +m^2
 = \partial_t^2 + (d-1) \frac{\dot{a}(t)}{a(t)} \partial_t
 -  \frac{\Delta_\Sigma}{a(t)^2} + m^2.
\eeq
For complete Riemannian manifolds $\Sigma$ the
operator
$-\Delta_\Sigma$ is self-adjoint, and
  by the spectral theorem we can diagonalize $-\Delta_\Sigma$. The
  Klein-Gordon operator  restricted to 
a  {\em``mode''}
 (a generalized eigenfunction) of
$-\Delta_\Sigma$ can be reduced to a 1-dimensional Schr\"odinger
operator.
Such operators are very well understood, see e.g. \cite{Y10,DeGeorgescu}.
Using the decomposition into modes, under
appropriate conditions one can
show the self-adjointness of the Klein-Gordon operator on $L^2(M)$
\cite{kaminski}.
For asymptotically stationary spacetimes, using scattering theory of
1-dimensional Schr\"odinger operators,  one can analyze in- and out-
states.
The identity 
       \[G_\op^\F(x,y)=G_{+-}^\F(x,y)\]
is  typically true \cite{DGass}.

\subsection{Global patch of de Sitter space}
\label{Global patch of de Sitter space}
The $d$-dimensional de Sitter space is defined as the
one-sheeted hyperboloid in the Minkowski space $\mathbb{R}^{1,d}$:
\begin{align}
 \dS_d := \{ x\in\mathbb{R}^{1,d}\;|\; -(x^0)^2+(\vec x)^2=1\}.
\end{align}
$\dS_d$ is a FLRW spacetime with a conformal factor that 
blows up exponentially. It can be analyzed rather completely. The theory of propagators on $\dS_d$
  is especially rich and surprising.

There exists a large literature about quantum field theory on
de Sitter spaces
\cite{ABDMPS19,BMS02,BGM94,BunchDavies78,FSS13,GS68,Hollands13,M85,CT68}.
  We will sum up what we
  know about propagators on 
$\dS_d$, based on \cite{DGass}. In this section we consider the whole
de Sitter space, which often is called the ``global patch of de Sitter
space''.  In the next section we consider the so-called ``Poincar\'e{}
patch of de Sitter space'', perhaps more relevant physically.

The de Sitter space can be interpreted as the {\em ``Wick rotated''
  $d$-dimensional sphere}. Analytically continuing the Green
  function of the sphere  we obtain a certain Feynman propagator.
  For $m^2>0$  
    it defines 
  a Wightman two-point function called the {\em Euclidean (or
    Bunch-Davies) state}.
It satisfies the Hadamard condition  and is believed to be
  the physical choice on the de Sitter space.

  The d'Alembertian on $\dS_d$ is essentially self-adjoint on
  $C_\mathrm{c}^\infty(\dS_d)$.  This is a special case of a
  general mathematical theorem saying that invariant differential
  operators on maximally symmetric pseudo-Riemannian manifolds are
  essentially self-adjoint \cite{vdBan84}. One can define and compute $G_\op^\F(x,y)$.

   The de Sitter space  is not asymptotically stationary.
   However,  for $m^2> (\frac{d-1}{2})^2$
it possesses two distinguished states
with an incoming behavior in the past, 
resp. outgoing in the future. The corresponding {\em in-} and  {\em out-2-point functions} are denoted
$G_-^{(+)}(x,y)$ and  
$G_+^{(+)}(x,y)$ resp.
The identity 
       \[G_\op^\F(x,y)=G_{+-}^\F(x,y)\]
is true.

In odd dimensions the in-state coincides with the
out-state:
\[G_{+}^{(+)}(x,y)=G_{-}^{(+)}(x,y).\]
In even dimensions this is not the case.
In all dimensions, 
the in- and out-states are distinct from the Euclidean state. 

One can classify all de Sitter invariant 2-point functions. They are
called {\em $\alpha$-vacua} \cite{Allen85,M85,BFH05}.  Among
them only the Euclidean one is Hadamard.

\subsection{Poincar\'e{} patch of de Sitter space}
\label{Poincar\'e{} patch of deSitter space}
The Poincar\'e{} patch is defined as the part of the de Sitter space
satisfying
\beq
x^0+x^d>0.\eeq
It can be parametrized by $(\eta,\xi)$
\beq x^0=\frac{1-\eta^2+\vec\xi^2}{2\eta},\quad
x^i=\frac{\xi^i}{\eta},\quad i=1,\dots,d-1;\quad
x^d=\frac{1+\eta^2-\vec\xi^2}{2\eta}.\eeq
$\eta$ is often replaced with  $\eta=\e^{-t}$.
In these coordinates the metric takes the form
\beq\frac{-\dd\eta^2+\dd\vec\xi^2}{\eta^2}=-\dd t^2+\e^{2t}\dd\vec\xi^2.\eeq
The d'Alembertian is particularly simple:
\beq
\eta^{-\frac{d-1}{2}}\Box
\eta^{\frac{d-1}{2}}=-\partial_t^2+\e^{-2t}\Delta_{\vec\xi}+\Big(\frac{d-1}{2}\Big)^2.\eeq

The Poincar\'e{}  patch is a globally hyperbolic manifold.
It is believed to describe approximately the 
history of spacetime after the Big Bang, which happened at $x^0\to-\infty$. Quantum field theory on the 
Poincar\'e{}  patch is described in numerous sources, e.g. in
\cite {ABDMPS19,FSS13}. We sketch  the operator
theoretic approach
to its propagators. We  follow the unpublished notes \cite{DGass2}.

The Poincar\'e{} patch 
has a lightlike boundary at $t=-\infty$ (or $\eta=\infty$). Therefore,
one should not be surprised that the d'Alembertian, which is clearly a
Hermitian operator on $C_\mathrm{c}^\infty$, is not essentially self-adjoint.
It has a family of self-adjoint de Sitter invariant extensions, which
seem to have no physical relevance.

The vector field $\partial_t$ is conformally Killing. It generates a group
of transformation of the Poincar\'{e}{} patch. For $m^2> (\frac{d-1}{2})^2$, the positive frequency
space of its generator at $t=-\infty$ defines a 2-point function which
is the restriction of the Euclidean 2-point function from the global
patch to the Poincar\'e{} patch. Suppose the corresponding
Fock vacuum is denoted $\Omega_0$.

The future end of the Poincar\'e{} patch, that is the region
$t\to+\infty$, essentially coincides with  the future end of the global
patch. Recall from the previous section that the out-state $\Omega_+$
has a well-behaved 2-point function in this end. The following Feynman
propagator
\beq G_{+,0}^\F(x,y):=\ii\frac{\left(\Omega_+|\T\big(\hat\phi(x)\hat\phi(y)\big)\Omega_0\right)}{(\Omega_+|\Omega_0)}\eeq
can be used in the in-out formalism.   For  $m^2> (\frac{d-1}{2})^2$ it coincides with
the boundary value of the resolvent of a distinguished closed
realization of $-\Box+m^2$. This closed realization is
non-self-adjoint. Its initial boundary condition is defined by the
Euclidean state. (We do not need to set boundary conditions at $t\to\infty$.)

As we mentioned in the introduction, in the de Sitter space it is physically preferred to use the in-in formalism with respect to the Euclidean state.

\subsection{Anti-de Sitter space}
$\AdS_d$ can be
defined as an embedded submanifold of $\mathbb{R}^{2,d-1}$:
\begin{align}
\label{eq:AdS_def}
 \AdS_d = \{ x \in \mathbb{R}^{2,d-1}\;|\; -(x^0)^2-(x^d)^2+(\vec x)^2 =-1 \}.
\end{align}
Physically, more useful is the {\em universal cover
 of anti-de Sitter space} $\tAdS_d$, which does not have closed
 timelike loops. Its quantum field theory is discussed e.g. in \cite
{AAK21,AMP18,AvisIS78,IW04,DF16}. We will discuss the operator-theoretic
 approach to propagators on 
$\tAdS_d$ following \cite{DGass}.
 
  $\tAdS_d$  
  is a maximally symmetric spacetime. Therefore,
the d'Alembertian  $\Box$ is essentially self-adjoint on $C_\mathrm{c}^\infty(\tAdS_d)$---there is no need to
 fix boundary conditions. One can define
the operator-theoretic Feynman and anti-Feynman propagators as the
limits of its resolvent.

Alternatively, one can use the evolution of the Cauchy data on the
space $\cW_\KG$ \cite{IW04}. For $m^2\geq
-(\frac{d-1}{2})^2+1$ this evolution is uniquely defined. For $m^2<-(\frac{d-1}{2})^2+1$
boundary conditions at spatial infinity are needed. For $-(\frac{d-1}{2})^2\leq
m^2<-(\frac{d-1}{2})^2+1$ there exists a distinguished boundary
condition (corresponding to the Friedrichs extension). In particular, we have  distinguished retarded and 
advanced propagators and a distinguished state. The corresponding
Feynman propagator agrees with the operator-theoretic one:
\[G_\op^\F(x,y)=  G_0^\F(x,y).\]

For $m^2 <-(\frac{d-1}{2})^2$ there are no distinguished
boundary conditions at spatial infinity.
 Retarded and advanced propagators are non-unique and none is distinguished.

\section{Quantum fields on curved spacetimes}
\label{Perturbative Quantum Field Theory on curved spacetimes}
\init

In its most common formulation the arena of  Quantum Field Theory is
the flat Minkowski space $\mathbb{R}^{1,d-1}$. It is however very
natural to consider quantum fields also on
globally hyperbolic Lorentzian manifolds. In this section we sketch
the basics of their theory.

We start with the free theory, which is easy to generalize from the
Minkowski space to the globally hyperbolic setting. Then we construct
the in-out generating function and the normalized in-out scattering operator
as perturbative formal series labelled by Feynman
diagrams. We will see that the off-shell and on-shell approach  yield the same
expressions.
 Unfortunately, most of  terms in these perturbative series are
ill-defined because of ultraviolet
divergences. They need to be renormalized, which is not described in
this paper.

\subsection{Various approaches to Quantum Field Theory in flat spacetime}

Even if we restrict
ourselves to the  Minkowski space, there is no universal
agreement concerning the goal of 
Quantum Field Theory.

It is often argued that   QFT on  the Minkowski space is described
by a {\em net of  $*$-algebras of
observables} corresponding to every bounded open region.
In the mathematically
oriented literature this is usually expressed
in terms of
two sets of axioms:
\begin{enumerate}
\item[a.] Haag-Kastler axioms;
\item[b.] Wightman axioms.
  \end{enumerate}
  In the  Haag-Kastler  axioms \cite{Haag}
observable algebras are von Neumann algebras.
In the 
Wightman axioms \cite{SW,GJ} they are algebras generated by smeared fields.

Both sets of axioms require that  the Einstein
causality, the Poincar\'e{} invariance, and the positivity of the
Hamiltonian are satisfied.

Another goal of Quantum Field Theory is  the computation of the
{\em scattering operator} (the ``S-matrix'').
The two goals are often compatible---the famous Haag-Ruelle
Theorem shows how to construct the S-matrix in  axiomatic
frameworks of observable algebras
\cite{Jost,Hepp1}. The Haag-Ruelle theory is a rigorous and elegant
version  of what in the physics literature is known as
the LSZ construction. It can be applied  if there exists 
 a discrete mass shell in the energy-momentum spectrum.

Most  physics textbooks on QFT,
e.g. \cite{bogoliubov,bjorken,IZ,BB,JR,We1,Sr}, do not discuss 
axioms for observable algebras. Instead, they try to construct directly vacuum
expectations of time ordered products of fields, which for brevity will
be called {\em vacuum expectations}. From them by the LSZ construction
one can compute
{\em scattering amplitudes}, which are essentially matrix elements of the
scattering operator.

Free QFT on a Minkowski spacetime is well understood rigorously and
nonperturbatively. 
Interacting models are typically constructed only
perturbatively, as formal power series.

In Sect. \ref{Abstract framework of perturbative Quantum Field Theory}
we have already described  two, essentially equivalent,
 formalisms that can be 
used for perturbative computation in Quantum Field Theory:
\begin{enumerate}
\item canonical quantization;
  \item path integrals.
\end{enumerate}
%Both are commonly used in physics literature in the Minkowski setting.
In this section we describe how to apply them in the setting of curved spacetimes.

%\%\%\%\%\%\%\%\%\%\%\%\%\%\%\%\%\%\%\%\%\%\%\%\%\%\%\%\%\%\%

 In  the path 
 integral formalism one
typically starts from the Lagrangian formulation of a classical
field theory.
Then one
 tries to construct  the vacuum expectations
from a certain perturbed infinite dimensional Fresnel integral with
the classical action in the exponent.

In the canonical formalism one first decomposes the spacetime as the product of time and a Cauchy surface,
$\mathbb{R}\times\Sigma$.  Then one quantizes the classical
field theory in the Hamiltonian setting, obtaining formally
a perturbed unitary evolution on a Hilbert space.

Both approaches produce a formal series of terms parametrized by
Feynman diagrams,  which if naively
computed are ill-defined.
In order to produce a meaningful series with finite terms one
needs to renormalize them.
%There are several methods of renormalizing Feynman diagrams, cut-off,
%Pauli-Villars, dimensional, BPHZ, essentially equivalent.

\subsection{Local algebras on curved spacetimes.}
\label{Local algebras.}

Free (linear) QFT can be generalized quite easily to  curved spacetimes in a
rigorous and nonperturbative way. Let us describe this generalization
for a scalar bosonic field \cite{hollands-wald2,BF,Rejzner,FewVerch,KhMo}.

We consider a globally hyperbolic spacetime $M$.
We would like to describe the theory of the bosonic field satisfying
\beq(-\square+Y(x)) \hat\phi(x)=0.\label{free}\eeq

%Elements of $M$ will be typically denoted $x,y$. 
Following the philosophy of both Wightman and Haag-Kastler axioms, 
to each bounded open
region of $M$ we introduce an algebra of observables.
Various authors use different,  essentially equivalent kinds of
$*$-algebras  to describe   observables.
They differ in their mathematical form, however this difference is
purely academic.
%Some of them yield $C^*$-algebras, others do not. 

Let us describe one of these algebras.
%(Then we will perturb it with an  interaction.)
For  $f\in C_\mathrm{c}^\infty(M)$ we introduce smeared fields 
$\hat\phi[f]$ satisfying
\begin{align}\label{free1}
\big[  \hat\phi[f], \hat\phi[g]\big]&=-\ii\int\int f(x)G^\PJ(x,y)
                                      g(y)\dd\Vol( x)\dd \Vol(y),\\
  \hat\phi[f]^*&=\hat\phi[\bar{f}].
\end{align}
The formula for the commutator is called the {\em Peierls
  bracket} and uses the Pauli-Jordan function introduced in Subsect.
\ref{On-shell setting}, see e.g. \eqref{paulijordan}.
For every open set $\mathcal{O}\subset M$ one introduces the $*$-algebra generated by 
$\hat\phi[f]$ with $\supp f\subset \cO$. Note that this construction does not give 
$C^*$-algebras, however in practice it is not a problem.

After specifying $*$-algebras of local observables, one needs  to describe a set of ``physically acceptable
states''. One usually assumes that they are {\em Fock}.  Such states
are completely
determined by specifying
%a fundamental decomposition $\cZ_\alpha^{(+)}\oplus \cZ_\alpha^{(-)}$
%with the  coresponding
their 2-point, or Wightman function
$G_\alpha^{(+)}(x,y)$,
 see Subsect.
\ref{On-shell setting}, see \eqref{wight1}, \eqref{wight2}.
Then one sets
\begin{align}\omega_\alpha(\hat\phi[f])&=0,\\
  \omega_\alpha\big(\hat\phi[f]\hat\phi[g]\big)&=
\int\int f(x) G_\alpha^{(+)}(x,y)
                                      g(y)\dd\Vol( x)\dd \Vol(y).\end{align}

Not all Fock states are regarded to be physically acceptable.  One usually demands
that they  satisfy the  Hadamard condition. As we mentioned before,
this condition is
related to the positivity of the
Hamiltonian  in the usual formulations of QFT on a flat spacetime.

There are
several justifications for the Hadamard condition. First, on  asymptotically stationary stable spacetimes the in-
and out-states are Hadamard. These states are automatically adopted by the path integral
formalism,  as we will see below.
Another important  justifications
for  the Hadamard condition is the fact that they allow us  to define
renormalized products and   time-ordered products of fields.

After constructing algebras of free fields and selecting a state,
 one would like to construct interacting
fields. Unfortunately, except for very few cases, we do not know how to do it
beyond the perturbative level.

In a large part of the literature  based on local algebras, renormalized
products are defined in the in-in setting  by the Epstein-Glaser method
\cite{hollands-wald2,BF,Rejzner, Scharf,Duetsch}. This method 
uses distributions on the physical spacetime, avoiding  the momentum
representation. Therefore, it is easy to
generalize to a curved setting.

Renormalization based on the method of
Feynman diagrams is  usually described on the flat Minkowski space
in the momentum space, 
e.g. \cite{IZ}.
We believe that this method can also be generalized to curved
spacetimes. Such generalization would require some additional
work and seems almost absent in the rigorous literature (see however \cite{Pot}).

\subsection{Classical field theory on curved spacetimes}

Consider  a classical theory given by the {\em Lagrangian
  density}
\begin{align}\label{lagr1}
  \cL(x)&:=\cL_0(x)-\lambda \cV(x),\\
    \cL_0(x)&:=-\frac12g^{\mu\nu}(x) \partial_\mu 
            \phi(x)\partial_\nu\phi(x)-\frac12Y(x)\phi(x)^2,\\
            \cV(x)&:=\cV(x,\phi(x)).
\end{align}
Here
$\cV(x)$ is a polynomial in the field $\phi$ with coefficients decaying
in  the future and the past.
We have the corresponding actions and Euler-Lagrange equations:
\begin{align}
  S_0(\phi):=\int \cL_0(x) \dd\Vol(x),&\quad
  S(\phi):=\int \cL(x)\dd\Vol(x),\\
 (-\Box+Y(x))\phi(x)=0,&\quad  (-\Box+Y(x))\phi(x)+\lambda\partial_{\phi(x)}\cV(x,\phi(x))=0.
  \end{align}

Functions $\cJ\in C_\mathrm{c}^\infty(M)$  will be used to define
source terms that perturb the  action:
\begin{align}
  \cL_0^J(x)&:=\cL_0(x)-\cJ(x)\phi(x),
  &
    \cL^J(x)&:=\cL(x)-\cJ(x)\phi(x),\\
  S_0^J(\phi):&=\int \cL_0^J(x)\dd\Vol(x),&
      S^J(\phi):&=\int \cL^J(x)\dd\Vol(x).
  \end{align}

  To introduce the Hamiltonian formalism we
  identify the spacetime $M$ with $]t_-,t_+[\times\Sigma$ by choosing coordinates in the
 {\em Arnowitt-Deser-Misner form}. That means,
$\{t\}\times\Sigma$ is Riemannian for all $t\in\mathbb{R}$,
 $\partial_t$ is always timelike, and
\begin{align}
  g_{\mu\nu} \dd x^\mu \dd x^\nu & = -\alpha^2 \dd t^2 + h_{ij} (\dd x^i + \beta^i \dd t) (\dd x^j + \beta^j \dd t),
\end{align}
where $[h_{ij}]$ is a Riemannian metric tensor on $\Sigma$,  $[h^{ij}]$ its inverse and $|h|$ its determinant. Thus
\begin{align}
\cL_0(x)=-\frac12h^{ij}\phi_{,i}\phi_{,j}+\frac{1}{2\alpha^{2}}\big(\phi_{,0}-\beta^i\phi_{,i}\big)^2-\frac12Y\phi^2.
\end{align}
Then we pass to the Hamiltonian description. 
%Forst we consider the free theory.
For any $t\in\mathbb{R}$, we introduce the conjugate
variable. It is the same for all the Lagrangians above:
\begin{align}
  \pi(x): &=\frac{\partial \cL_0(x)\sqrt{|g|( 
                  x)}}{\partial \dot\phi(x)}
       \\&=\frac{\sqrt{|h|(x)}}{\alpha(x)}\big(\phi_{,0}(x)-\beta^i(x)\phi_{,i}(x)\big)           
                  %=\frac{\partial \cL_0^J(t,\vec x)\sqrt{|g|(t,\vec 
                  %x)}}{\partial \dot\phi(t,\vec x)}\\
% & =\frac{\partial \cL(t,\vec x)\sqrt{|g|(t,\vec 
   % x)}}{\partial \dot\phi(t,\vec x)}=\frac{\partial \cL^J(t,\vec x)\sqrt{|g|(t,\vec 
    %x)}}{\partial \dot\phi(t,\vec x)}
.\end{align}
In the usual way, from the  Lagrangian densities $\cL_0$, $\cL$ we
obtain the time-dependent free and perturbed  Hamiltonian \beq 
H_0(t),\qquad H(t)=H_0(t)+V(t),\eeq
 both expressed in terms of the canonical
variables $\phi(t,\vec x)$, $\pi(t,\vec x)$.
We also have similar objects including the source term:
\beq 
H_0^J(t)=H_0(t)+J(t),\quad H^J(t)=H(t)+J(t),\eeq
\subsection{Canonical quantization on a spacetime.}
\label{Canonical quantization.}

The canonical quantization approach looks closer to the usual Quantum
Mechanics than the path integral approach: it involves Hilbert spaces
and operators. Therefore, we describe it first, following the formalism described in
Subsections \ref{Classical
    fields in Hamitonian formalism}---Subsections \ref{Scattering operator in canonical formalism}.

We first quantize the free theory, given by the action $S_0$,
 by assuming the canonical commutation relations
at time $t=0$:
\begin{align}\label{time0}
  [\hat\phi(\vec x),\hat\phi(\vec y)]=[\hat\pi(\vec x),\hat\pi(\vec y)]&=0,\\
  [\hat\phi(\vec x),\hat\pi(\vec y)]&=\ii\delta(\vec x-\vec y). 
\end{align}
In the definition of quantized Hamiltonians $\hat H_0(t)$
the ordering problem arises. We try to quantize it using the Weyl
quantization---we hope that the infinite
additive constant will cancel anyway in final expressions.
We have the free evolution, as in \eqref{quad3}:
\begin{align}\label{quad3..}
  U_0(t_+,t_-):=\Texp\Big(-\ii\int_{t_-}^{t_+}\hat H_0(t)\dd t\Big).
  % U(t_+,t_-):=\Texp\Big(-\ii\int_{t_-}^{t_+}\hat H(t)\dd t\Big),
\end{align}
The freely evolved fields
\begin{align}
  \hat  \phi_0(t,\vec x):=&U_0(0,t) \hat  \phi(\vec x)U_0(t,0),\\
    \hat  \pi_0(t,\vec x):=&U_0(0,t) \hat  \pi(\vec x)U_0(t,0)
\end{align}
satisfy the same commutation relations as time zero fields \eqref{time0}.
They also satisfy the Peierls commutation relations:
\begin{align}\label{free1.}
\phi_0[f]&:=\int f(x) \phi_0(x)\dd\Vol( x),\quad f\in C_\mathrm{c}^\infty(M );\\  
\big[  \hat\phi_0[f], \hat\phi_0[g]\big]&=-\ii\int\int f(x)G^\PJ(x,y)
                                      g(y)\dd\Vol( x)\dd\Vol( y),\\
  \hat\phi_0[f]^*&=\hat\phi_0[\bar{f}].
\end{align}

 The perturbations $ V(t)$ and $V^J(t)$ are quantized
 without a problem, because they involve only $\phi(\vec x)$ and no
 $\pi(\vec x)$. We 
 obtain self-adjoint operators
\beq\hat V(t)= V(t,\hat\phi),\quad\hat V^J(t)= V^J(t,\hat\phi).\eeq
 The full evolution is formally the
 ``Trotterization'' of the two evolutions:
\begin{align}\label{trotter1}
U(t_+,t_-)&=\lim_{n\to\infty}\prod_{j=1}^nU_0(t_j,t_{j-1})\e^{-\ii \frac{T}{n}\hat 
            V(t_{j-1})},\\
  U^J(t_+,t_-)&=\lim_{n\to\infty}\prod_{j=1}^nU_0(t_j,t_{j-1})\e^{-\ii \frac{T}{n}\hat 
  V^J(t_{j-1})},
\end{align}
as in \eqref{grows}.

             We introduce 
in- and out-states $\Omega_\alpha$, $\Omega_\beta$ at times $t_+$ and
$t_-$.
It is good to impose on them the Hadamard condition, because then we 
can expect that all terms in the perturbative expansion can be renormalized.
We want to compute
\begin{align}
Z_{\alpha,\beta}(J,t_+,t_-)&:=\frac{\big(\Omega_{\alpha}|U^J(t_+,t_-)\Omega_{\beta}\big)}
              {\big(\Omega_{\alpha}|U(t_+,t_-)\Omega_{\beta}\big)}.
%               \\ Z(J)=Z(J,+\infty,-\infty)&:=\lim_{t_+,-t_-\to+\infty} Z(J;t_+,t_-).
\end{align}

We transport the states $\Omega_\alpha,$ $\Omega_\beta$ to $t=0$ by
the free evolution, obtaining $\Omega_{\alpha,0}$, $\Omega_{\beta,0}$.
We introduce the (free) {\em $\beta-\alpha$ Feynman propagator}
\begin{align}
 \ii\frac{ (\Omega_{\alpha,0}|T(\hat\phi_0(t,\vec x) \hat\phi_0(s,\vec y)) \Omega_{\beta,0})}{(\Omega_{\alpha,0}|\Omega_{\beta,0})}&=
                                                  G_{\alpha,\beta}^\F(t,\vec
                                                                                                                                  x;s,\vec
                                                                                                                                  y).\end{align}

The generating function $Z_{\alpha,\beta}(J,t_+,t_-)$ is given by a
series in Feynman diagrams, where in the lines we put the $-\ii$ times
$\beta-\alpha$ Feynman propagator.

These terms  need to be {\em renormalized}. This can be done by including 
local  counterterms with higher powers of the coupling constant to the 
action: $\sum\limits_{n=1}^\infty\lambda^n S_n$. We will not discuss this.

Assume that the system is asymptotically stationary and stable, so
that the free Hamiltonian $\lim\limits_{t\to\pm\infty}H_0(t)$ has limits
$H_0^\pm$ which are positive.
Let us choose the in/out-states $\Omega_\beta=\Omega_-$, $\Omega_\alpha=\Omega_+$ given by the ground states of the asymptotic
free Hamiltonians:
$\hat H_{0\pm}:=\lim_{t\to\pm\infty}\hat H_0(t)$.
As we mentioned in Section 
\ref{Asymptotically stationary stable spacetimes.}, in this situation the  states $\Omega_-$ and $\Omega_+$ are automatically Hadamard.
We can now compute
 \begin{align}
  Z(J)
   &:=\lim_{t_+,-t_-\to+\infty}   Z_{+,-}(J,t_+,t_-)\\
&=     \lim_{t_+,-t_-\to+\infty}   \frac{\big(\Omega_+|U^J(t_+,t_-)\Omega_-\big)}
  {\big(\Omega_+|U(t_+,t_-)\Omega_-\big)}\end{align}
using the in-out Feynman propagator
\begin{align}
 \ii\frac{ (\Omega_{+,0}|T(\hat\phi_0(t,\vec x) \hat\phi_0(s,\vec y)) \Omega_{-,0})}{(\Omega_{+,0}|\Omega_{-,0})}&=
                                                  G_{+,-}^\F(t,\vec
                                                                                                                x;s,\vec y).\end{align}

\subsection{Path integrals on a spacetime.}
\label{Path integrals.}

Let us now describe the path integral approach to perturbative QFT on
a curved spacetime $M$, following 
the formalism described in
 Subsections
  \ref{Action integral}---\ref{Full dynamics as a path integral}.

The generating function of the {\em free theory} is formally given by
%the path integral
\beq 
Z_0(J)=\frac{\int\exp\big(\ii S_0^J(\phi)\big)\cD\phi}
  {\int\exp\big(\ii S_0(\phi)\big)\cD\phi}.\label{gener1}
  \eeq
Mathematicians often say that this expression is ill defined, because
it does not correspond to a measure. As explained in Section
\ref{Gaussian/Fresnel integrals and Feynman diagrams}, it
makes sense as a formal {\em Fresnel integral}.

In fact the action can be formally rewritten as
  \[S_0(\phi)= -\frac12\big(\phi|\big(-\Box+Y(x)\big)\phi\big)
    ,\]where we use the scalar product of $L^2(M)$.
  Suppose that we can interpret $-\Box+Y(x)$ as a closed operator on
  $L^2(M)$, e.g. it is {\em  essentially self-adjoint}. Then,
  following \eqref{feyn3b},
it is natural to {\em define}
                   \begin{align}Z_0(J)&=\exp\Big(\frac{\ii}{2}\int\int
                     \cJ(x)G_\op^\F(x,y)\cJ(y)\dd\Vol(x)\dd\Vol( y)\Big),\\
   &                  \text{where }\quad G_\op^\F:=
                                       (-\Box+Y(x)-\ii0)^{-1}
                                      .
                     \end{align}
Thus the operator-theoretic Feynman propagator $ G_\op^\F(x,y)$ appears naturally in
the path integral formalism.

The generating function of the {\em full theory} is formally given by
%the path integral
\begin{align}
&Z(J)=\frac{\int\exp\big(\ii S^J(\phi)\big)\cD\phi}
  {\int\exp\big(\ii S(\phi)\big)\cD\phi}.\label{genera}
%  =&\frac{\sum_{n,m,k}\int\frac{\ii^{n-m}\lambda^{nk}
  %   S_k(\phi)^nJ(\phi)^m}{n!m!}\exp\big(\ii S_0(\phi)\big)\cD\phi}
    % {\sum_{n,k}\int\frac{\ii^n\lambda^{nk}
    % S_k(\phi)^n}{n}\exp\big(\ii S_0(\phi)\big)\cD\phi}.
\end{align}
After expanding the numerator and denominator in Feynman diagrams, the
``vacuum bubbles'' (those without ``insertions'', or  "source
vertices") cancel. Therefore, we obtain a formal series in powers of $\lambda$ labelled
by Feynman
  diagrams with at least one insertion (sometimes called ``linked diagrams'' \cite{FW}).
  The Feynman propagator $G_\op^\F$ times $-\ii$ needs to be inserted at each line.

As we discussed in Section
\ref{Asymptotically stationary stable spacetimes.}, the problem of defining a closed
(preferably self-adjoint) realization of $-\Box+Y(x)$ is often
automatically solved in an asymptotically stationary situation. In
fact, we then expect, and often we can prove, that
$-\Box+Y(x)$ is  essentially self-adjoint.

%At the end we use the LSZ formalism to
%construct the 
%scattering operator. This amounts to moving  the
%support of the sources $J$ in the generating function  \eqref{genera} to $x^0\to -\infty$ and $x^0\to+\infty$. 

As we mentioned in Section 
\ref{Asymptotically stationary stable spacetimes.}, in this situation the operator-theoretic and in-out Feynman 
propagators usually coincide 
       \beq G_\op^\F(x,y)=G_{+-}^\F(x,y).\eeq
 Thus the canonical and path integral formalisms are equivalent if we
consider asymptotically stationary stable Klein-Gordon equation.

If we have a slab spacetime, that is $M=]t_-,t_+[\times\Sigma$, then we
need to fix initial and final boundary conditions for
$-\Box+Y(x)$. In the in-out approach we can do this by choosing an initial and final state,
preferably satisfying the Hadamard property. On the operator level,
this can be interpreted as imposing 
(non-self-adjoint) initial and final conditions, 
which lead to an invertible closed realization of $-\Box+Y(x)$. Its inverse
$(-\Box+Y(x)-\ii0)^{-1}$ can be then used as the Feynman propagator, see \cite{DS22}.
Putting the source at $t_-$ and $t_+$, we can compute the normalized
unitary dynamics.

\section{Concluding remarks}

One can argue that  the in-out formalism is the most natural formalism for many problems of quantum physics, including
 QFT on curved spacetimes. Actually, some important ideas of quantum physics are easier 
 to see on curved spacetimes than  on the Minkowski space. For instance,  the on-shell formalism, canonical quantization and the Hamiltonian framework on one hand, and the off-shell formalism, path integrals and the Lagrangian framework on the other hand, look quite different on curved spacetimes. (At the end they usually turn out to be equivalent).

For many researchers the main motivation for QFT on curved spacetimes
comes from General Relativity---a geometric theory of gravitation. 
A lot of attention has been devoted to  the Semiclassical Einstein
Equation and to the quantized
energy-momentum tensor.
%In my opinion, a large part of the results in the direction
%of GR based on QFT are not very satisfactory.

In our opinion, QFT on curved spacetimes
is an important theory independently of its
possible  implications about backreaction on gravitation.
Even without a motivation coming from General Relativity, 
it is remarkably  natural and interesting.
%As we try to argue in our paper, QFT on curved spacetimes is in particular a 
%source of exciting, difficult  and natural problems in functional analysis. 

There are still basic questions about the in-out approach to QFT on curved spacetimes which are not understood rigorously.
 It would be interesting to  extend  the BPHZ or Pauli-Villars renormalization method to curved spacetimes.  
The existence of the in-out and operator-theoretic Feynman propagators, as well as  Hadamard states in various settings is the subject of active unfinished research, using advanced tools of microlocal and functional analysis.

 \medskip

\noindent{\bf AI statement.}
AI was used for proofreading, references and making pictures.

 \medskip

\noindent{\bf 
Acknowledgement.}
This  work has received no external funding
%was supported by National Science Center of Poland under the
  %  grant UMO-2019/35/B/ST1/01651.

%\appendix

\end{document}